\pdfoutput=1
\documentclass[aps,pra,reprint,superscriptaddress,longbibliography]{revtex4-2}
\usepackage[T1]{fontenc}
\usepackage[english]{babel}
\usepackage{lmodern}
\usepackage{amsmath,amssymb}

\usepackage{bm}
\usepackage{graphicx}
\usepackage{booktabs}
\usepackage{xurl}
\usepackage{microtype}
\usepackage{hyperref}
\newcommand{\vect}[1]{\bm{#1}}
\newcommand{\dd}{\mathop{}\!\mathrm{d}}
\newcommand{\e}{\mathrm{e}}
\newcommand{\ii}{\mathrm{i}}
\newcommand{\modecell}[1]{\raggedright #1\par}

\hypersetup{
    hidelinks,
    pdftitle={Mesoscopic Dynamics under Broken Symmetries: From Quantum Chaos to Topological Whispering-Gallery Modes},
    pdfauthor={Tim Rudolph, Jung-Wan Ryu, and Martina Hentschel},
    pdfdisplaydoctitle=true
}
\graphicspath{{figures/}}

\setcitestyle{numbers,square,comma}

\makeatletter
\g@addto@macro\ps@titlepage{%
  \def\@oddfoot{\hfil\normalfont\footnotesize
    This preprint is licensed under the
    \href{https://creativecommons.org/licenses/by-nc/4.0/}{Creative Commons Attribution--NonCommercial 4.0 International License}.\hfil}%
  \let\@evenfoot\@oddfoot}
\makeatother

\begin{document}

\title{Mesoscopic Dynamics under Broken Symmetries:\texorpdfstring{\\}{ }
From Quantum Chaos to Topological Whispering-Gallery Modes}
\author{Tim Rudolph}
\affiliation{Institute of Physics, Technische Universität Chemnitz, D-09107 Chemnitz, Germany}

\author{Jung-Wan Ryu}
\affiliation{Center for Trapped Ion Quantum Science, Institute for Basic Science (IBS), Daejeon 34126, Republic of Korea }
\affiliation{Basic Science Program, Korea University of Science and Technology (UST), Daejeon 34113, Republic of Korea}

\author{Martina Hentschel}
\affiliation{Institute of Physics, Technische Universität Chemnitz, D-09107 Chemnitz, Germany}

\begin{abstract}
Symmetry breaking can profoundly alter the dynamical properties of mesoscopic systems,
giving rise to phenomena ranging from quantum chaos to topologically nontrivial modes.
Here, we explore these consequences using whispering-gallery modes (WGMs) and their
trajectory counterparts as paradigmatic examples of regular dynamics associated with
rotational symmetry and the conservation of angular momentum. We first follow their fate
under broken rotational symmetry in real and momentum space, as encountered in
non-circular billiards and circular bilayer graphene cavities with trigonal warping,
where the loss of angular-momentum conservation can give rise to chaotic dynamics. We
complement these settings by constructing a time-reversal-symmetry-broken system that
nevertheless retains the key ingredients underlying WGM formation. A circular-disk Chern
insulator (CI) combines intrinsically dissipation-free charge transport, provided by the
quantum anomalous Hall (QAH) response and chiral edge states, with a rotationally
symmetric geometry that preserves angular momentum, such that the emergence of WG-type
modes can be expected. Indeed, solving the self-consistent Maxwell problem, we identify
topological whispering-gallery modes (TWGMs) characterized by unidirectional propagation,
strong edge localization, and exceptionally weak intrinsic radiative damping.
\end{abstract}

\maketitle

\section{Introduction}
Nonlinear dynamics and the presence of symmetries play crucial roles in shaping the
dynamical behavior of physical systems on all scales.
Their interplay provides a powerful perspective on the dynamics of complex systems,
especially when symmetry breaking is addressed. While symmetries impose structural
constraints on the equations of motion and their solutions, nonlinear interactions
introduce a dependence of the dynamics on the state of the system itself. Breaking a
symmetry or inserting a perturbation to an integrable system  can therefore modify not
only the properties of individual modes but alter the dynamical behavior of the
system~as~a~whole.

The fate of the phase-space tori in integrable dynamical systems subject to a (slight)
perturbation is a question at the center of nonlinear dynamics. It started with the works
of Henri Poincaré~\cite{Poincare1890ThreeBody,Poincare1892Methods}, comprises the studies
of Lyapunov~\cite{Lyapunov1907Stability}, Lorenz~\cite{Lorenz1963Deterministic},
Feigenbaum~\cite{Feigenbaum1978Quantitative} and many
others~\cite{RuelleTakens1971Turbulence, Bunimovich}, and led to substantial insights
such as the Poincaré--Birkhoff
theorem~\cite{poincare1912sur,birkhoff1913proof,birkhoff1926extension} and the
Kolmogorov--Arnold--Moser (KAM) theorem~\cite{Kolmogorov1954Conservation,
arnold1989mathematical,Moser1962InvariantCurves} that are now part of nonlinear dynamics
textbooks~\cite{liebermannlichtenbergspringer1970,goldstein:mechanics,arnold1989mathematical,Ott2002Chaos}.

The field of quantum chaos, the quantum mechanical description of systems with a
classically chaotic counterpart, opened a fascinating new field of research on the border
between quantum-classical correspondence and quantum
dominance~\cite{Smilansky1992ClassicalQuantumScattering,DoronSmilansky1992ChaoticSpectroscopy,DoronSmilansky1992SemiclassicalBilliards}
in the late 1980s. The experimental realization of ballistic billiard-type systems on the
micrometer scale, so-called mesoscopic systems for electrons and photons ranging from
quantum dots in two-dimensional electron gases via microwave billiards to microcavity
lasers and eventually graphene~\cite{akkermansbuch, VahalaBook,revgraphMcCann}, boosted
this field.

Another research area that is driven by symmetry considerations, especially the
consequences of gauge symmetries, is that of quantum field theory ranging from quantum
electrodynamics via the electroweak theory to quantum
chromodynamics~\cite{PeskinSchroeder1995,Weinberg1995}.
This approach was central to the formulation of the Standard Model in high energy
physics~\cite{Schwartz2013}.

\begin{figure*}[!t]
    \centering
    \includegraphics[width=1\linewidth]{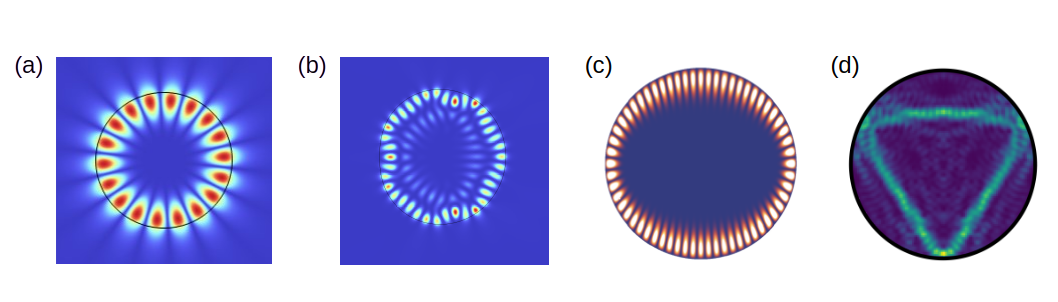}
    \caption{Whispering gallery modes (WGMs) subject to different kinds of symmetry breaking in various systems. (a) Pristine WGM in a circular optical microcavity with conservation of angular momentum (here, the angular momentum quantum number $m=9$). (b) Whispering-gallery-like mode (WGM-like) in a deformed microcavity of Lima\c{c}on geometry. Angular momentum is not conserved, but total internal reflection ``guides'' the mode along the cavity boundary and ensures a high $Q$ factor (associated with a long lifetime of the mode). (c) and (d) show modes in closed circular cavities with anisotropies in momentum space. (c) is a WGM-like mode in a birefringent optical cavity, where the preferred direction of propagation is along the vertical axis. (d) shows a bilayer graphene (BLG) cavity with trigonal warping, i.e. a triangular deformation of the Fermi line away from the circle. The associated three preferred propagation directions can be combined to the (stable) triangular resonance shown. All resonances have counterparts in a trajectory representation along the lines of wave-ray~correspondence. }
    \label{fig:fig1-variouswgms}
\end{figure*}

The focus of this work will be on the dynamical consequences of symmetry breaking in
mesoscopic systems, with typical energies about ten orders of magnitude lower and
characteristic sizes on the micrometer scale, corresponding in some cases to a few
wavelengths. While symmetry breaking was found to enable applications such as microcavity
lasers~\cite{limacon,revunidir1,revunidir2,xiaoAsymmetricResonantCavities2010},
we will
illustrate the interplay of symmetry breaking schemes and dynamical properties of
mesoscopic systems using whispering-gallery modes (WGMs) in a circular cavity as a
starting point. We will discuss their fate when the rotational symmetry of the billiard
geometry is broken in various ways. First, we will consider symmetry breaking in real
space, i.e. billiards with a non-circular cavity geometry such as the Lima\c{c}on and the
stadium billiard. Second, we will keep the circular billiard geometry, but break
rotational invariance in momentum space. Bilayer-graphene (BLG) systems with their
characteristic trigonal warping belong to this class, as well as birefringent optical
billiards (Fig.~\ref{fig:fig1-variouswgms}).
We will briefly review how different
types of symmetry breaking affect WGMs or WGM-like modes. In
particular, we will discuss which properties are preserved and which
are modified or lost depending on how the symmetry is broken. These
properties include ultra-high $Q$ factors, modes propagating along
the boundary, localization in the total internal reflection region of
phase space, and~so~on.

Third, as the main contribution of this work, we demonstrate the emergence of WGM-like
modes in time-reversal-symmetry-broken systems by solving Maxwell's equations
self-consistently for a circular-disk Chern insulator (CI). Here, rather than a contrast
in refractive index, the jump in the Chern number across the cavity boundary gives rise
to a topologically protected edge state that, through the quantum anomalous Hall (QAH)
response, drives an exceptionally weakly damped electrodynamical eigenmode. The proposed
framework thus provides a proof of concept for such topological whispering gallery modes
(TWGMs) and paves the way for quantitative resonance predictions in QAH devices.

\section{Whispering gallery modes under symmetry breaking in real and momentum space}

\begin{figure*}[!t]
    \centering
    \includegraphics[width=1\linewidth]{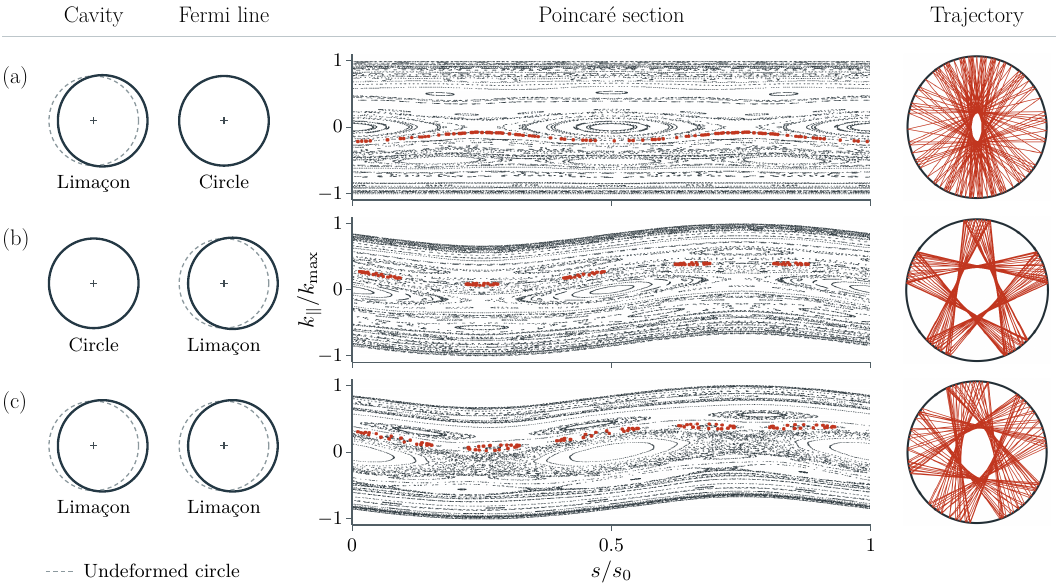}
    \caption{Comparison of deformations in real space (cavity geometry) and
momentum space (Fermi line), with a non-circular dispersion relation
corresponding to anisotropic dynamics. The left panels show the geometries
in real and momentum space for a circle and a Lima\c{c}on deformation
\(r(\varphi)=R_0(1+\varepsilon_1\cos\varphi)\) with \(\varepsilon_1=0.2\).
The right panels show the resulting Poincaré surface of section (PSOS)
and a sample trajectory, marked with red symbols in the PSOS. We compare
three geometry combinations, with deformations in (a) real space, (b)
momentum space, and (c) both. For each combination, 250 random initial
conditions are propagated for 250 reflections in a hard-wall billiard. The
circle--circle combination, whose PSOS consists of horizontal lines due to
conservation of angular momentum, is not shown here.}
    \label{fig:compRealMom}
\end{figure*}

The dynamics of billiard systems can be efficiently visualized in the Poincaré surface of
section (PSOS) that combines real and phase space information. To this end the
four-dimensional phase space of a two-dimensional billiard is mapped onto a phase-space
plane by using energy conservation (due to time-translation symmetry) and restricting the
spatial coordinate to a surface of section, typically the billiard boundary. Using
Birkhoff coordinates, namely the arclength $s$ along the billiard boundary and the
momentum parallel to the interface tangent (this is conserved even in the anisotropic
case and is equal to the sine of the angle of incidence in the isotropic situation), the
fingerprint of a particle trajectory is mapped in the PSOS. For a circular billiard in an
isotropic environment, there will be no perturbation of angular momentum conservation,
and the PSOS will consist of horizontal lines reflecting the conservation of the angle of
incidence at each reflection point.

The effects of breaking rotational symmetry in real space, momentum space, or both are
illustrated in Fig.~\ref{fig:compRealMom} in the form of a graphical table. The columns
illustrate the real space geometrical shape of the billiard, a possible anisotropy  in
momentum space captured by the (generalized) Fermi line, the corresponding PSOS and a
sample trajectory in real space. Any deformation of the circle can be considered; we
choose the so-called Lima\c{c}on shape here (see Ref.~\cite{BLG3} for more deformations),
with a polar coordinate representation \(r(\varphi)=R_0(1+\varepsilon_1\cos\varphi)\). In
Fig.~\ref{fig:compRealMom}(a) the situation of a deformed billiard in an isotropic space
is shown. The perturbation is not too strong ($\varepsilon_1=0.2$), and KAM tori are
visible together with emergent chaotic regions of phase space. A slightly perturbed
WGM-like mode (here reaching close to the center) is shown.
Figure~\ref{fig:compRealMom}(b) shows that very similar dynamics can be induced by
breaking the isotropic symmetry of momentum space in the same way as the real-space
symmetry in a). Here, a Fermi line of Lima\c{c}on shape is considered. The boundary in
the PSOS can not be a straight line any more, but rather varies reflecting range of
boundary momenta in the momentum space geometry. Combining both symmetry breakings,
cf.~Fig.~\ref{fig:compRealMom}(c), does not change the situation qualitatively here, but
can potentially be used to tailor the phase space of the resulting system in a
controlled~way~\cite{BLG2}.

A rich example is the case of BLG that was in detail discussed in
Refs.~\cite{BLG1,BLG2,BLG3,BLG4neu,Heller_PNAS-doi:10.1073/pnas.2538081123}. Here, the
momentum anisotropy is known as trigonal warping indicating three preferred propagation
directions (per valley)~\cite{revgraphMcCann}. They can be combined to yield a stable
triangular orbit~\cite{BLG1} - in a circular cavity geometry! We point out the existence
of an unstable periodic orbit of triangular shape hosted by the unstable fixed point in
between the stable ones, as expected from the Poincaré-Birkhoff theorem that we apply
here to a perturbation originating in momentum space.

\section{Topological whispering gallery modes in time-reversal symmetry broken systems}
\label{Sec_topol}

\begin{figure*}[!t]
    \centering
    \includegraphics[width=.95\linewidth]{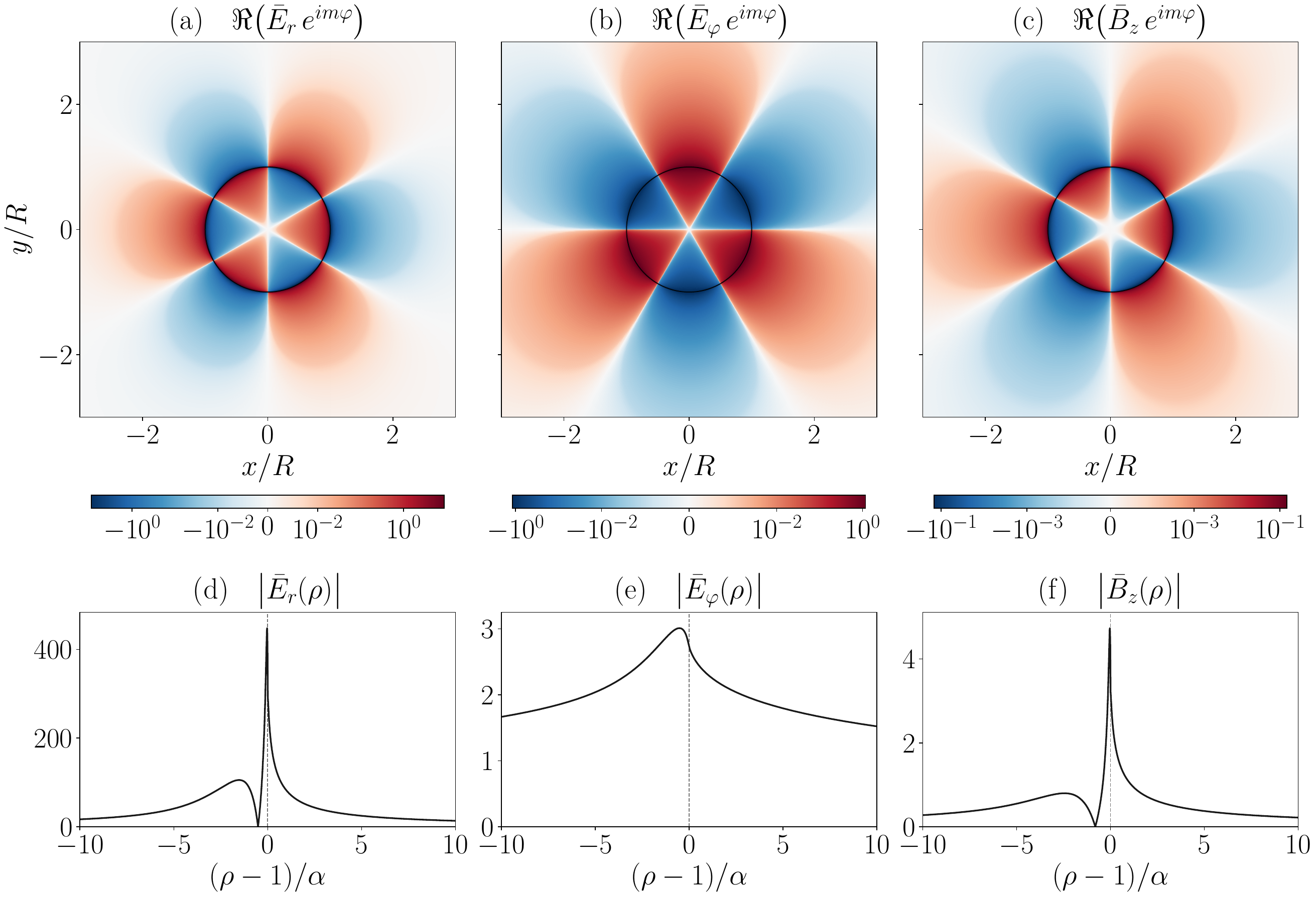}
    \caption{
        Regular electromagnetic field components of the \(m=+3\) TWGM in the
        source plane at \(t=0\). Panels~(a)--(c) show the physical real parts of
        \(\overline{E}_r\), \(\overline{E}_\varphi\), and
        \(\overline{B}_z\), respectively,
        using symmetric-logarithmic color scales.
        Panels~(d)--(f) show the corresponding amplitude
        magnitudes resolved in detail near the disk edge.
        The map colors saturate at a threshold encompassing 99.5\% of the
        sampled absolute field values, whereas the amplitude profiles retain
        the resolved peaks. Black circles and dashed lines mark the disk boundary.
    }
    \label{fig:twgm-fields}
\end{figure*}

We consider a circular Chern insulator of radius \(R\) and Chern number
\(C=1\), with dimensionless radial coordinate \(\rho=r/R\). A chiral electronic edge state carries a charge wave along the disk edge. Its electric field drives a Hall current in the two-dimensional
bulk, and the resulting redistribution of charge feeds back on the
wave. The Chern-insulating state breaks time-reversal symmetry, while
the disk retains rotational symmetry. Its modes can therefore be
chosen with angular and temporal dependence
\(\exp[\ii(m\varphi-\omega t)]\). We determine their dimensionless
resonance frequencies \(\Omega=\omega R/c\) by solving Maxwell's
equations with outgoing radiation conditions. The edge model,
electrodynamic reduction, and numerical method are given in
Appendices~\ref{app:twgm-model}--\ref{app:twgm-numerics}.

Unless varied explicitly, the edge width is
\(\alpha=a/R=10^{-3}\), the edge-state velocity is
\(\nu=v_{\mathrm{edge}}/c=-10^{-3}\), and the background relative
permittivity is \(\epsilon_{\mathrm b}=10\)~\cite{Qiu2022,Pertsova2016,Martinez2024}. On the branch
\(\Re(\Omega)<0\), we find resonances for each positive \(m\) investigated
and none for
\(m\leq0\). Their azimuthal phase velocity
\(	R\Re(\omega)/m\) has the sign of \(v_{\mathrm{edge}}\). The conjugate
representation \((-m,-\omega^*)\) describes the same direction of
propagation.

\subsection{Field and current distributions}
\label{sec:twgm-characterization}

We express the field amplitudes as
\(\overline{\vect{E}}=(R/\xi)\widehat{\vect{E}}\) and
\(\overline{\vect{B}}=(R/\xi)\widehat{\vect{B}}\), with arbitrary potential
scale \(\xi\). In the sheet plane \(z=0\), the regular components are
\(\overline{E}_r\), \(\overline{E}_\varphi\), and \(\overline{B}_z\).
All three decay rapidly away from the edge of the CI
[Fig.~\ref{fig:twgm-fields}(a)--(c)].

\begin{figure*}[!t]
    \begin{minipage}[t]{.486\linewidth}
    \vspace{0pt}
    \centering
    \includegraphics[width=.83\linewidth,trim=0 0 695.15bp 0,clip]{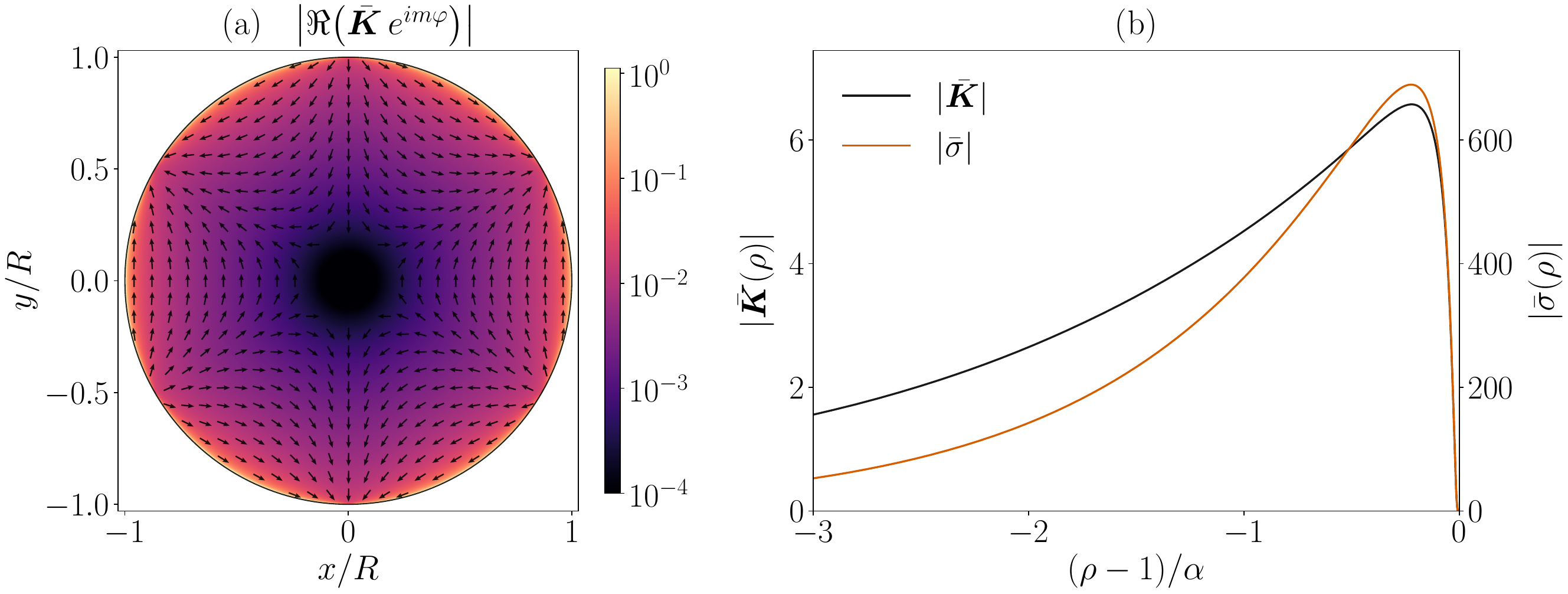}
    \par\smallskip
    \includegraphics[width=.99\linewidth,trim=580bp 0 0 0,clip]{twgm-current.pdf}
    \caption{
        Sheet-current density \(\overline{\vect{K}}=4\pi R\,\widehat{\vect{K}}/(c\,\xi)\) of the \(m=+3\) TWGM in
        Fig.~\ref{fig:twgm-fields} at \(t=0\).
        In panel~(a), color shows the magnitude of the physical real part on a logarithmic scale, while equal-length arrows indicate its
        local direction. Panel~(b) compares the amplitude magnitudes of the sheet current
        and charge densities, \(|\overline{\vect{K}}(\rho)|\) (left axis)
        and \(|\overline{\sigma}(\rho)|\) (right~axis), on linear scales,
        where \(\overline{\sigma}
        =4\pi R\,\widehat{\sigma}/(\epsilon_{\mathrm b}\xi)\).
    }
    \label{fig:twgm-current}
    \end{minipage}
    \hfill
    \begin{minipage}[t]{.486\linewidth}
    \vspace{0pt}
    \centering
    \includegraphics[width=.923\linewidth]{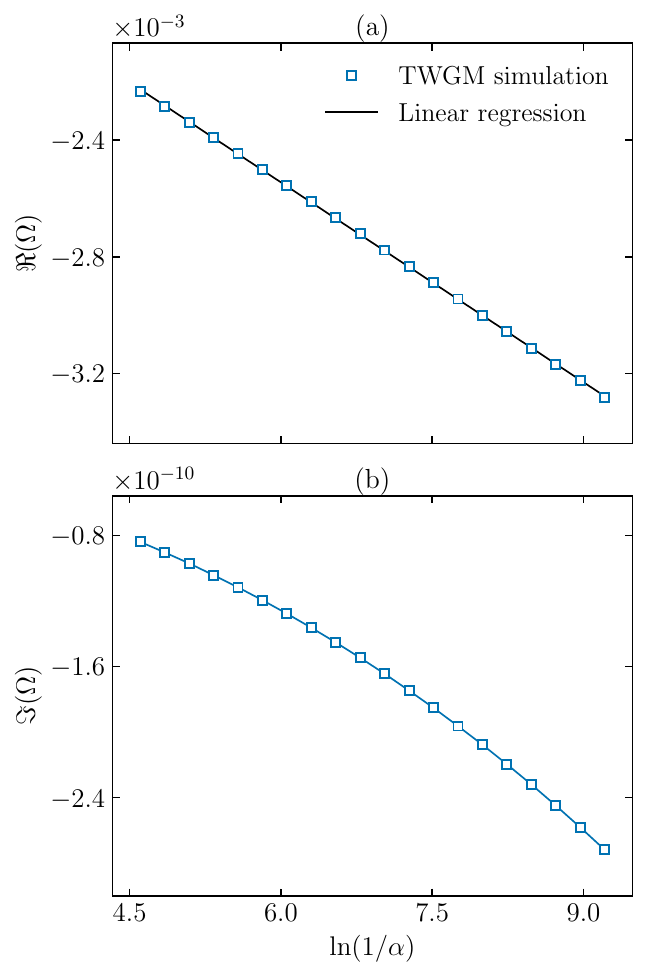}
    \caption{
        Dependence of the \(m=+1\) TWGM eigenfrequency on the relative
        edge-state width \(\alpha\). The real part in panel~(a) exhibits a
        highly linear dependence on \(\ln(1/\alpha)\) and is shown together
        with the corresponding least-squares regression. Panel~(b) gives the imaginary part, indicating weak intrinsic radiative~damping.
    }
    \label{fig:twgm-alpha-eigenfrequencies}
    \end{minipage}
\end{figure*}

The electric-field pattern admits a quasistatic interpretation in terms
of the potential generated by the edge-charge wave. At fixed time, the
physical radial field reverses sign near a radial extremum of the
potential slightly inside the disk boundary. The azimuthal field vanishes at the
angular extrema of the potential, yielding an angular shift of
\(\pi/(2m)\) between the two field patterns.
The amplitude profiles in Fig.~\ref{fig:twgm-fields}(d)--(f) resolve
sharp near-boundary peaks and interior minima of
\(|\overline{E}_r|\) and \(|\overline{B}_z|\), whereas
\(|\overline{E}_\varphi|\) varies more broadly across the edge region.
Within the quasistatic approximation, the azimuthal electric-field amplitude is
proportional to the scalar-potential amplitude divided by radius, whereas the
radial electric-field amplitude is proportional to its radial derivative, accounting for their
different radial sharpness.
The analogous radial structure of \(\overline{B}_z\) follows from Biot--Savart
superposition of the azimuthal currents, yielding partial cancellation inside the edge
region and a pronounced peak on~its~outer~flank.

Through the QAH response, \(\overline{E}_r\) drives an azimuthal Hall current, while
\(\overline{E}_\varphi\) drives radial currents that alternately charge and discharge the
edge region [Fig.~\ref{fig:twgm-current}(a)]. This redistribution advances the
edge-charge wave and thereby sustains the self-consistent field pattern. The associated
charge displacement exhibits curvature into the disk interior but remains confined by the
strong radial decay of the mode, consistent with analogous edge-charge dynamics in
quantum Hall systems~\cite{Volkov1988}.
Where the edge charge has largely decayed, the radial field still drives an azimuthal
Hall current that reinforces the edge-state drift, giving the sheet current a broader
inward profile than the charge [Fig.~\ref{fig:twgm-current}(b)].

\subsection{Resonance frequencies and edge-state~confinement}

The oscillation frequency increases approximately linearly with \(m\)
for the first three harmonics (Table~\ref{tab:paper-twgm-eigenfrequencies}),
as expected for an edge wave with a nearly constant phase velocity.
The disk is deeply subwavelength. For the first harmonic the background
wavelength is \(\lambda_{\mathrm b}\approx723R\), which strongly suppresses
coupling to propagating radiation. Higher harmonics can radiate only
through multipoles with \(\ell\geq |m|\)~\cite{Jackson1999}. The resolved
damping decreases between \(m=+1\) and \(m=+2\). For \(m=+3\), the radiative
linewidth is too small to resolve reliably in the~\mbox{numerical calculation}.

\begin{table}[!htbp]
    \centering
    \caption{
        Logarithmic real-frequency magnitude
        \(u=\log_{10}|\Re(\Omega)|\) and relative damping
        \(v=\log_{10}(-\Im(\Omega)/|\Re(\Omega)|)\)
        of the dimensionless TWGM eigenfrequencies \(\Omega\). The dash marks an unresolved linewidth. Setting it to zero at the
        fitted real frequency gives the same residual to two significant figures.
    }
    \label{tab:paper-twgm-eigenfrequencies}
    \begin{tabular}{@{}r@{\hspace{2em}}r@{\hspace{2em}}r@{}}
        \toprule
        \(m\) & \multicolumn{1}{c}{\(u\)} & \multicolumn{1}{c@{}}{\(v\)} \\
        \midrule
        \(+1\) & \(-2.56\) & \(-7.24\) \\
        \(+2\) & \(-2.28\) & \(-11.38\) \\
        \(+3\) & \(-2.12\) & \multicolumn{1}{c@{}}{\textemdash} \\
        \bottomrule
    \end{tabular}
\end{table}

The transverse confinement of the edge state also controls the TWGM
frequency. Edge-magnetoplasmon (EMP) theory~\cite{Volkov1988,Martinez2024} predicts a logarithmic
dependence at fixed \(m\), which the \(m=+1\) sweep confirms
[Fig.~\ref{fig:twgm-alpha-eigenfrequencies}(a)]. The fitted slope of
\(\Re(\Omega)\) versus \(\ln(1/\alpha)\), \(-2.28\times10^{-4}\),
differs by only \(1.7\%\) from the EMP prediction of \(-2.32\times10^{-4}\)
when the transverse width of the charge wave scales as \(w\propto\alpha R\).
Appendix~\ref{app:frequency-scales}
gives the dispersion and fit. Throughout the same range, the imaginary part remains many orders
of magnitude smaller than the real part, although its magnitude
grows with oscillation frequency due to stronger coupling to
far-field radiation [Fig.~\ref{fig:twgm-alpha-eigenfrequencies}(b)].

\begin{figure*}[!t]
    \centering
    \includegraphics[width=.95\linewidth]{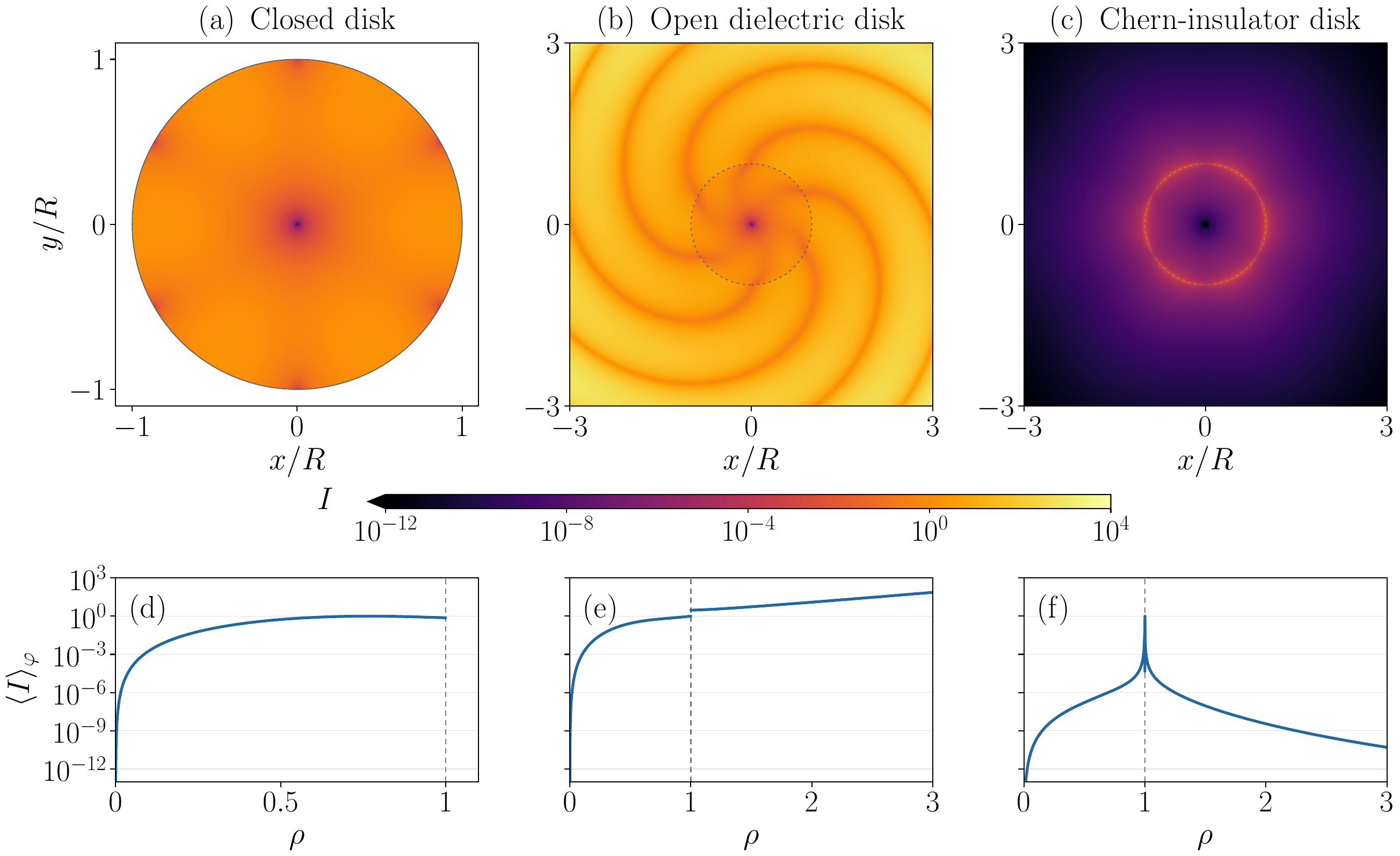}
    \caption[Electric intensity of three disk modes]{Electric intensity of three \(m=+3\) modes at \(t=0\).
        (a,d) Air-filled disk with a perfectly conducting boundary.
        (b,e) Open dielectric disk (\(n_{\mathrm d}=1.5\)) in air at its
        first internal transverse electric (TE) resonance~\cite{Dettmann2009Disk}.
        The optical modes have radial index \(p=1\) and dimensionless
        wavenumbers \(\kappa=k_{\mathrm b}R=4.20119\) and
        \(3.04157-1.04147\,\ii\), respectively, with
        \(\overline E_r(1^-)\) chosen real.
        (c,f) TWGM in the sheet plane of a \(C=1\) disk with
        \(\epsilon_{\mathrm b}=10\) and
        \(\Re(\kappa)=\sqrt{\epsilon_{\mathrm b}}\,\Re(\Omega)=-0.02373\).
        Panels (a)--(c) show
        \(I = \sum_{j=r,\varphi} [\Re(\overline{E}_j(\rho)e^{im\varphi})]^2\)
        on a common logarithmic color scale. Panels (d)--(f) give the
        azimuthal mean
        \(\langle I\rangle_\varphi = \frac{1}{2}(|\overline{E}_r|^2 + |\overline{E}_\varphi|^2)\)
        versus \(\rho = r/R\). Its largest value inside each disk is normalized to unity. Circles and dashed lines mark \(\rho=1\).}
    \label{fig:compWGM}
\end{figure*}

\begin{table*}[!t]
    \centering
    \caption{Confinement and propagation of whispering-gallery and related modes.}
    \label{tab:wgm-comparison}
    \small
    \setlength{\tabcolsep}{.014\linewidth}
    \begin{tabular}{@{}p{.25\linewidth}p{.285\linewidth}p{.409\linewidth}@{}}
        \toprule
        \modecell{\textbf{System}} & \modecell{\textbf{Physical mechanism}} & \modecell{\textbf{Characteristic behavior}} \tabularnewline
        \midrule
        \modecell{Conducting-walled disk} & \modecell{Perfect reflection at the wall} & \modecell{Degenerate clockwise and counterclockwise~WGMs} \tabularnewline
        \addlinespace[3pt]
        \modecell{Open dielectric disk~\cite{Dettmann2009Disk}} & \modecell{Total internal reflection} & \modecell{Radiative leakage at the curved interface} \tabularnewline
        \addlinespace[3pt]
        \modecell{Lima\c{c}on cavity~\cite{limacon}} & \modecell{Smooth boundary deformation} & \modecell{Long-lived WGM-like modes with directional~emission} \tabularnewline
        \addlinespace[3pt]
        \modecell{Birefringent disk~\cite{anisodisk}} & \modecell{Elliptic isofrequency contour} & \modecell{Preferred axis of propagation} \tabularnewline
        \addlinespace[3pt]
        \modecell{Bilayer graphene cavity~\cite{BLG1}} & \modecell{Trigonally warped Fermi line} & \modecell{Three preferred directions can support stable triangular~orbits} \tabularnewline
        \addlinespace[3pt]
        \modecell{Chern-insulator disk} & \modecell{Chiral edge transport and bulk~Hall~response} & \modecell{Edge-bound charge wave with a single sense~of~circulation} \tabularnewline
        \bottomrule
    \end{tabular}
\end{table*}

The agreement with EMP dispersion connects the TWGM to a propagating
edge-charge wave. The self-consistent Maxwell description also gives
its field pattern and radiative loss. Future work could extend the framework to material-specific edge
dispersions, multiple edge channels for \(|C|>1\), and cavities with
broken~\mbox{rotational symmetry}.

\subsection{Comparison with optical whispering~gallery~modes}
\label{sec:twgm-optical-comparison}

Figure~\ref{fig:compWGM} compares the \(m=+3\) TWGM with the lowest
radial TE modes of the conducting-walled disk and the open dielectric disk.
The closed-disk intensity is distributed over~a~broad~annulus.

At the dielectric interface, continuity of the normal electric displacement
allows the radial electric field to jump, while the tangential field
is continuous. This accounts for the step in Fig.~\ref{fig:compWGM}(e).
The subsequent outward rise is characteristic of an outgoing resonance
at \mbox{complex frequency}~\cite{Dettmann2009Disk}.

The TWGM intensity is concentrated near the disk edge. Its two maxima lie
just inside the disk, on opposite sides of the sign reversal of the
dominant radial field. The azimuthal field keeps the intervening minimum
finite, as the edge-resolved component profiles in
Fig.~\ref{fig:twgm-fields}(d,e) illustrate. This confinement originates
in the chiral edge state supported by the change of Chern number across~the~boundary.

\section{Summary}

For isotropic circular billiards, we have seen how angular-momentum
conservation keeps grazing rays near the boundary. Deforming the wall changes
the angle of incidence from one reflection to the next, while an
anisotropic dispersion can favor particular ray directions even in a
circular cavity (Table~\ref{tab:wgm-comparison}).
Geometry can favor emission in a particular direction from a deformed
dielectric cavity even when light can circulate in either sense. In contrast, the
TWGM inherits its sense of circulation from the chiral edge channel,
whose direction is set by the sign of the Chern-number jump.

At frequencies
below the bulk gap, the charge wave can propagate only along the narrow
electronic edge channel at the Chern-number jump. Confining the charge
to this narrow region concentrates the near field more tightly than in
the optical disks at the same angular harmonic.

The ideal edge current of a TWGM is dissipationless, and the bulk Hall current is
perpendicular to the electric field. Radiation therefore sets the
intrinsic lifetime, as in the transparent dielectric disk. Edge drift
and the Hall response to the Coulomb field set the phase velocity of the
charge wave~\cite{Martinez2024}. The charge wave travels much more slowly
than light in the surrounding medium, so the radiation wavelength greatly
exceeds the disk diameter. The resulting weak coupling to radiation gives
the TWGM a longer lifetime than the dielectric reference.

\begin{acknowledgments}
The authors gratefully acknowledge the computing time made available to them on the
high-performance computer at the NHR Center of TU Dresden. This center is jointly
supported by the Federal Ministry of Research, Technology and Space of Germany and the
state governments participating in the NHR
(\href{https://www.nhr-verein.de/unsere-partner}{\mbox{www.nhr-verein.de/unsere-partner}}).
\end{acknowledgments}

\appendix

\section{Finite-width edge model and Maxwell~equations}
\label{app:twgm-model}

\subsection{Model and electrodynamic eigenproblem}
\label{sec:model}

We consider a CI disk of radius \(R\), Chern
number \(C=1\), effective relative permittivity
\(\epsilon_{\mathrm b}\), and a single chiral edge-state branch. Its
electrodynamics combines the QAH response of the
two-dimensional bulk with the dissipationless current carried by the
propagating edge state. We study small electrodynamic excitations about
a static, non-universal background solution and denote the corresponding
linear perturbations of the electric field, magnetic field, edge line
charge density, and edge current by
\(\vect{E}\), \(\vect{B}\), \(\lambda\), and \(I_{\mathrm{edge}}\), respectively. The corresponding excess charge and current densities decompose into bulk
and edge contributions,
\(\rho_{\mathrm{total}}=\rho_{\mathrm{bulk}}+\rho_{\mathrm{edge}}\) and
\(\vect{j}_{\mathrm{total}}=\vect{j}_{\mathrm{bulk}}+\vect{j}_{\mathrm{edge}}\).
The sheet charge and current densities in Fig.~\ref{fig:twgm-current} are
\[
    \sigma=\int\dd z\,\rho_{\mathrm{total}},\qquad
    \vect{K}=\int\dd z\,\vect{j}_{\mathrm{total}}.
\]

In Gaussian cgs units, the linear Chern--Simons response of the
two-dimensional CI~\cite{Thouless1982,Haldane1988}, with QAH conductivity
\(\sigma_H=Ce^2/h\), is
\begin{align}
    \rho_{\mathrm{bulk}}(\vect{r},t) &= -\frac{\sigma_H}{c}\, \chi_a(r) B_z(r,\varphi,0,t)
    \delta(z), \label{eq:paper-bulk-charge} \\
    \vect{j}_{\mathrm{bulk}}(\vect{r},t) &= \sigma_H \chi_a(r) \hat{\vect{z}}\times
    \vect{E}(r,\varphi,0,t) \delta(z). \label{eq:paper-bulk-current}
\end{align}
Here, \(\delta(z)\) confines the CI to the plane \(z=0\), while
\(\chi_a(r)\) is a smooth radial indicator of the disk. The finite
radial extent of the edge state is represented by a normalized profile
\(f_a(R-r)\) of characteristic width \(a\), which decays exponentially
into the bulk~\cite{Hegde2023EdgeSelective} and is regularized
as detailed in Appendix~\ref{app:smooth-edge-profile}. The radial
indicator is chosen consistently with
\begin{equation}
    -\partial_r\chi_a(r)
    =
    f_a(R-r).
    \label{eq:paper-edge-profile-relation}
\end{equation}

For a single edge branch linearized near the Fermi point~\cite{Sokolik2024},
the drift-current and line-charge perturbations obey
\begin{equation}
    I_{\mathrm{edge}}(\varphi,t)=v_{\mathrm{edge}}\,\lambda(\varphi,t),
    \label{eq:paper-edge-current-relation}
\end{equation}
where circular symmetry makes the Fermi velocity \(v_{\mathrm{edge}}\)
uniform along the disk edge. The corresponding edge
sources therefore are
\begin{align}
    \rho_{\mathrm{edge}}(\vect{r},t) &= f_a(R-r) \lambda(\varphi,t) \delta(z), \label{eq:paper-edge-charge} \\
    \vect{j}_{\mathrm{edge}}(\vect{r},t) &= v_{\mathrm{edge}}\, f_a(R-r) \lambda(\varphi,t)
    \hat{\vect{\varphi}} \delta(z). \label{eq:paper-edge-current}
\end{align}
The finite edge width reflects the penetration of the edge state into
the bulk and regularizes its logarithmically singular electromagnetic
self-field, as discussed in
\mbox{Appendix~\ref{sec:logarithmic-singularity-green-kernel}}.

We express Maxwell's equations in matter through the scalar and vector
potentials
\(\vect{E}=-\nabla\Phi-c^{-1}\partial_t\vect{A}\) and
\(\vect{B}=\nabla\times\vect{A}\). In the generalized Lorenz gauge
\begin{equation}
    \frac{\epsilon_{\mathrm b}}{c}\partial_t\Phi
    +
    \nabla\cdot\vect{A}
    =
    0,
    \label{eq:paper-lorenz-gauge}
\end{equation}
the inhomogeneous Maxwell equations reduce to
\begin{align}
    \Box_{\epsilon_{\mathrm b}}\Phi &= \frac{4\pi}{\epsilon_{\mathrm b}}\rho_{\mathrm{total}}, \label{eq:paper-scalar-wave-equation} \\
    \Box_{\epsilon_{\mathrm b}}\vect{A} &= \frac{4\pi}{c}\vect{j}_{\mathrm{total}}, \label{eq:paper-vector-wave-equation}
\end{align}
where \(\Box_{\epsilon_{\mathrm b}}\) denotes the generalized
d'Alembert operator~\cite{Jackson1999}.

Since the radial dependence of the edge degree of freedom is already
prescribed by \(f_a(R-r)\) as a quantum-mechanical constraint, charge
conservation is imposed after radial coarse graining over the
finite-width edge region \(\Gamma\). This yields
\begin{equation}
    \begin{aligned}
        &\left( B^a\partial_t + C^a v_{\mathrm{edge}}\,\partial_\varphi \right) \lambda(\varphi,t) \\
        &\quad {}+ \sigma_H \int_{\Gamma} r\,\dd r\, f_a(R-r) E_\varphi(r,\varphi,0,t) = 0,
    \end{aligned}
    \label{eq:paper-edge-continuity}
\end{equation}
where \(B^a\approx R\) and \(C^a\approx1\) for \(a\ll R\), with their
precise definitions and the derivation given in
Appendix~\ref{app:effective-edge-continuity}. The resulting wave
equations, constitutive relations, and effective edge continuity
condition form a source-free self-consistency problem in which chiral
edge-charge propagation is coupled through \(E_\varphi\) to the QAH response of the CI
and thereby to the electromagnetic
field generated by the mode itself.

\subsection{Smooth exponential edge profile}
\label{app:smooth-edge-profile}

A radial edge profile of characteristic width \(a\) is conveniently
constructed from a normalized dimensionless profile \(F(y)\) according
to
\begin{equation}
    f_a(R-r)
    =
    \frac{1}{a}
    F\!\left(
        \frac{R-r}{a}
    \right),
    \label{eq:app-edge-profile-scaling}
\end{equation}
with
\(\int_{-\infty}^{\infty}\dd y\,F(y)=1\).
The one-sided exponential
\(F_0(y)=\e^{-y}\Theta(y)\) would provide the desired decay into the
bulk, but its non-smooth behavior at the boundary can impair numerical
stability. We therefore employ the \(C^\infty\) regularization
\begin{equation}
    F_\eta(y)
    =
    \frac{1}{\mathcal{N}_\eta}
    \exp\!\left(
        -y-\frac{\eta}{y}
    \right)
    \Theta(y),
    \label{eq:app-smooth-edge-profile}
\end{equation}
with normalization
\begin{equation}
    \mathcal{N}_\eta
    =
    \int_0^\infty
    \dd y\,
    \exp\!\left(
        -y-\frac{\eta}{y}
    \right),
    \label{eq:app-edge-profile-normalization}
\end{equation}
where \(0<\eta\ll1\) is a numerical smoothing parameter. The limit
\(\eta\to0^+\) recovers the one-sided \mbox{exponential profile}.

\subsection{Effective edge continuity equation}
\label{app:effective-edge-continuity}

Since the excess charge and current densities are distributionally
confined to \(z=0\), charge conservation is first integrated over the
normal coordinate and subsequently coarse grained over the finite-width
edge region \(\Gamma\),
\begin{equation}
    \int_{\Gamma}
    r\,\dd r
    \int_{-\infty}^{\infty}
    \dd z\,
    \left(
        \partial_t\rho_{\mathrm{total}}
        +
        \nabla\cdot\vect{j}_{\mathrm{total}}
    \right)
    =
    0.
    \label{eq:app-continuity-integrated-full}
\end{equation}
After the \(z\)-integration, the divergence of the bulk Hall current
contributes
\begin{equation}
    \sigma_H
    f_a(R-r)
    E_\varphi(r,\varphi,0,t)
    +
    \frac{\sigma_H}{c}
    \chi_a(r)
    \partial_t B_z(r,\varphi,0,t),
    \label{eq:app-bulk-current-divergence}
\end{equation}
where the profile relation Eq.~\eqref{eq:paper-edge-profile-relation}
and Faraday's law were used.
The time derivative of the bulk charge yields
\begin{equation}
    -\frac{\sigma_H}{c}
    \chi_a(r)
    \partial_t B_z(r,\varphi,0,t),
    \label{eq:app-bulk-charge-time}
\end{equation}
so that the two terms proportional to \(\chi_a\partial_t B_z\)
cancel identically.

The corresponding edge contributions in the \(z=0\) plane are
\begin{equation}
    f_a(R-r)
    \partial_t\lambda(\varphi,t)
    \label{eq:app-edge-charge-time}
\end{equation}
from the edge charge and
\begin{equation}
    \frac{v_{\mathrm{edge}}}{r}
    f_a(R-r)
    \partial_\varphi\lambda(\varphi,t)
    \label{eq:app-edge-current-divergence}
\end{equation}
from the edge current, so that the remaining radial coarse graining
gives
\begin{equation}
    \begin{aligned}
        &\int_{\Gamma} r\,\dd r\, f_a(R-r)
            \biggl[\partial_t\lambda(\varphi,t) + \sigma_H E_\varphi(r,\varphi,0,t) \\
        &\qquad {}+ \frac{v_{\mathrm{edge}}}{r}\partial_\varphi\lambda(\varphi,t)\biggr] = 0,
    \end{aligned}
    \label{eq:app-continuity-integrated}
\end{equation}
which is Eq.~\eqref{eq:paper-edge-continuity} after introducing the
geometric factors
\begin{align}
    B^a &= \int_{\Gamma} r\,\dd r\, f_a(R-r), \\
    C^a &= \int_{\Gamma} \dd r\, f_a(R-r).
\end{align}

\section{Reduction of the electrodynamic~eigenproblem}
\label{app:twgm-reduction}

\subsection{Azimuthal harmonics and outgoing fields}
\label{sec:maxwell-reduction}

Time-translation and rotational symmetry allow the decomposition of the
unknowns
\(
\vect{X}=(\Phi,\vect{A},\lambda)
\)
according to
\begin{equation}
    \vect{X}(r,\varphi,z,t)
    =
    \widehat{\vect{X}}(r,z)
    \e^{\ii m\varphi-\ii\omega t},
    \label{eq:paper-angular-harmonic-ansatz}
\end{equation}
where \(m\in\mathbb{Z}\) is the angular mode index and \(\omega\) the
corresponding eigenfrequency. The scalar and vectorial wave operators
then become
\begin{align}
    \mathcal{H}_m &= k_{\mathrm b}^2 + \Delta_m, \label{eq:paper-scalar-helmholtz-operator} \\
    \mathcal{H}_m^{\mathrm{vec}} &= k_{\mathrm b}^2 + \Delta_m^{\mathrm{vec}}, \label{eq:paper-vector-helmholtz-operator}
\end{align}
respectively, with background wavenumber
\(k_{\mathrm b}=\sqrt{\epsilon_{\mathrm b}}\,\omega/c\). Here
\(\Delta_m\) and \(\Delta_m^{\mathrm{vec}}\) denote the \(m\)-resolved
scalar and vectorial cylindrical Laplacians.

Since all material sources are distributionally confined to \(z=0\),
the reduced Helmholtz equations are naturally converted into integral
equations. The outgoing Green kernel of \(\mathcal{H}_m\),
\begin{equation}
    G_m(r,z,r',z',\omega)
    =
    \int_0^{2\pi}
    \dd\vartheta\,
    \frac{
        \exp\!\left[
            \ii\left(
                k_{\mathrm b}D
                -
                m\vartheta
            \right)
        \right]
    }{
        4\pi D
    },
    \label{eq:paper-green-kernel}
\end{equation}
with the propagation distance
\begin{equation}
    D
    =
    \sqrt{
        r^2+r'^2
        -2rr'\cos\vartheta
        +(z-z')^2
    },
    \label{eq:paper-green-distance}
\end{equation}
satisfies
\begin{equation}
    \mathcal{H}_mG_m(r,z,r',z',\omega)
    =
    -\frac{\delta(r-r')\delta(z-z')}{r}.
    \label{eq:paper-green-kernel-equation}
\end{equation}
Its derivation from the three-dimensional outgoing Helmholtz Green
function is provided in
\mbox{Appendix~\ref{app:green-kernel-reduced-helmholtz}}.

The radial and azimuthal components of the reduced vector Helmholtz equation
are diagonalized by the basis transformation
\begin{equation}
    \widehat{A}_{\pm}
    =
    \widehat{A}_r
    \pm
    \ii\widehat{A}_{\varphi},
    \label{eq:paper-circular-potentials}
\end{equation}
for which
\begin{equation}
    \left[
        \mathcal{H}_m^{\mathrm{vec}}
        \widehat{\vect{A}}
    \right]_{\pm}
    =
    \mathcal{H}_{m\pm1}
    \widehat{A}_{\pm},
    \label{eq:paper-vector-diagonalization}
\end{equation}
as shown in
Appendix~\ref{app:circular-vector-helmholtz}. Since the sheet current
has no normal component, the outgoing Green solution gives
\(\widehat{A}_z=0\).

We measure distances in units of \(R\), with \(\rho=r/R\) and
\(\zeta=z/R\). The dimensionless parameters are \(\Omega=\omega R/c\),
\(\nu=v_{\mathrm{edge}}/c\), \(\alpha=a/R\), and
\(\gamma_H=4\pi\sigma_H/c\).
Appendices~\ref{app:polar-regularity-potentials} and~\ref{app:dimensionless-integral-problem}
give the regularity conditions at the origin and the integral equations
for the dimensionless unknowns \(\vect{x}=(\phi,a_+,a_-,\Lambda)\).

Because all material sources are supported on the disk
\(0\leq\rho\leq1\) at \(\zeta=0\), self-consistency needs to be imposed
only there, while the electromagnetic field in the surrounding space
is reconstructed from the Green representation. The outgoing radiation
condition renders the resulting eigenproblem non-Hermitian, with the
self-consistent eigenfrequency \(\Omega\) generally~complex.

\subsection{Green kernel of the reduced Helmholtz operator}
\label{app:green-kernel-reduced-helmholtz}

\textit{Proof.}
The three-dimensional outgoing Helmholtz Green function admits the
angular Fourier expansion
\begin{equation}
    G(\vect{x},\vect{x}',\omega)
    =
    \frac{1}{2\pi}
    \sum_{m\in\mathbb{Z}}
    \e^{\ii m(\varphi-\varphi')}
    G_m(r,z,r',z',\omega).
    \label{eq:app-green-fourier-expansion}
\end{equation}
Since \(G_m\) is independent of \(\varphi\),
\begin{equation}
    \begin{aligned}
        &\left( \Delta+k_{\mathrm b}^2 \right) \left[ \e^{\ii m\varphi}G_m(r,z,r',z',\omega) \right] \\
        &\quad {}= \e^{\ii m\varphi} \mathcal{H}_mG_m(r,z,r',z',\omega).
    \end{aligned}
    \label{eq:app-green-operator-reduction}
\end{equation}
At the same time,
\begin{equation}
    \left(
        \Delta+k_{\mathrm b}^2
    \right)
    G(\vect{x},\vect{x}',\omega)
    =
    -\frac{
        \delta(r-r')
        \delta(\varphi-\varphi')
        \delta(z-z')
    }{r}.
    \label{eq:app-green-three-dimensional-equation}
\end{equation}
Using
\begin{equation}
    \delta(\varphi-\varphi')
    =
    \frac{1}{2\pi}
    \sum_{m\in\mathbb{Z}}
    \e^{\ii m(\varphi-\varphi')}
    \label{eq:app-angular-delta}
\end{equation}
and comparing Fourier coefficients yields
\begin{equation}
    \mathcal{H}_mG_m(r,z,r',z',\omega)
    =
    -\frac{
        \delta(r-r')
        \delta(z-z')
    }{r}.
    \label{eq:app-green-reduced-result}
\end{equation}
The explicit representation in
Eq.~\eqref{eq:paper-green-kernel} follows immediately by taking the
corresponding Fourier coefficient of the outgoing Helmholtz Green
function~\cite{Jackson1999}
\(\exp(\ii k_{\mathrm b}D)/(4\pi D)\) and therefore inherits its
outgoing radiation condition.
\hfill\(\square\)

\subsection{Diagonalization in the circular basis}
\label{app:circular-vector-helmholtz}

\textit{Proof.}
For the circular components
\(
\widehat{A}_{\pm}
=
\widehat{A}_r
\pm
\ii\widehat{A}_{\varphi}
\),
the radial and azimuthal parts of the \(m\)-resolved cylindrical vector
Laplacian combine to
\begin{equation}
    \left[
        \Delta_m^{\mathrm{vec}}
        \widehat{\vect{A}}
    \right]_{\pm}
    =
    \left(
        \Delta_m
        -
        \frac{1}{r^2}
        \mp
        \frac{2m}{r^2}
    \right)
    \widehat{A}_{\pm}.
    \label{eq:app-vector-circular-laplacian}
\end{equation}
Since
\begin{equation}
    m^2+1\pm2m
    =
    (m\pm1)^2,
    \label{eq:app-angular-index-identity}
\end{equation}
the right-hand side equals
\(\Delta_{m\pm1}\widehat{A}_{\pm}\), which gives
\begin{equation}
    \left[
        \mathcal{H}_m^{\mathrm{vec}}
        \widehat{\vect{A}}
    \right]_{\pm}
    =
    \mathcal{H}_{m\pm1}
    \widehat{A}_{\pm}.
    \label{eq:app-vector-circular-result}
\end{equation}
\hfill\(\square\)

\subsection{Polar regularity of the potentials}
\label{app:polar-regularity-potentials}

\textit{Proof.}
A smooth single-valued Cartesian scalar field with angular dependence
\(\e^{\ii n\varphi}\) has a radial coefficient of the form
\(r^{|n|}g(r^2)\), with \(g\) smooth~\cite{Boyd2001}. The scalar potential therefore
satisfies
\begin{equation}
    \widehat{\Phi}(r,z)
    =
    r^{|m|}
    \widehat{\phi}(r,z),
    \label{eq:app-scalar-polar-regularity}
\end{equation}
where \(\widehat{\phi}\) is smooth and even in \(r\).

Let \(\widetilde{A}_x(r,\varphi,z)\) and
\(\widetilde{A}_y(r,\varphi,z)\) denote the Cartesian components of the
spatial amplitude
\(
\widetilde{\vect{A}}(r, \varphi, z)
=
\widehat{\vect{A}}(r,z)\e^{\ii m\varphi}
\)
of the full vector potential. The Cartesian--cylindrical transformation gives
\begin{equation}
    \widetilde{A}_x(r,\varphi,z)
    \pm
    \ii\widetilde{A}_y(r,\varphi,z)
    =
    \widehat{A}_{\pm}(r,z)
    \e^{\ii(m\pm1)\varphi}.
    \label{eq:app-vector-cartesian-circular}
\end{equation}
Thus, the circular components carry the effective angular mode indices
\(m\pm1\), and Cartesian smoothness requires
\begin{equation}
    \widehat{A}_{\pm}(r,z)
    =
    r^{|m\pm1|}
    \widehat{a}_{\pm}(r,z),
    \label{eq:app-vector-polar-regularity}
\end{equation}
where \(\widehat{a}_{\pm}\) are smooth and even in \(r\). These
factorizations enforce the required smoothness and uniqueness of the
scalar and vector potentials at the coordinate singularity \(r=0\).
\hfill\(\square\)

\subsection{Dimensionless integral eigenproblem}
\label{app:dimensionless-integral-problem}

The dimensionless edge profile and radial indicator are defined by
\begin{align}
    f_\alpha(1-\rho) &= Rf_a(R-\rho R), \label{eq:app-dimensionless-edge-profile} \\
    \chi_\alpha(\rho) &= \chi_a(\rho R). \label{eq:app-dimensionless-indicator}
\end{align}
Introducing an arbitrary potential scale \(\xi\), the regularity
factorizations of
Appendix~\ref{app:polar-regularity-potentials} are written as
\begin{align}
    \widehat{\Phi}(r,z) &= \xi \rho^{|m|} \phi(\rho,\zeta), \label{eq:app-dimensionless-scalar-potential} \\
    \widehat{A}_{\pm}(r,z) &= \xi \rho^{|m\pm1|} a_{\pm}(\rho,\zeta), \label{eq:app-dimensionless-circular-potential}
\end{align}
while the reduced edge line charge density is made dimensionless according to
\begin{equation}
    \Lambda
    =
    \frac{4\pi}{\xi\epsilon_{\mathrm b}}
    \widehat{\lambda}.
    \label{eq:app-dimensionless-line-charge}
\end{equation}

The dimensionless propagation distance is
\begin{equation}
    \mathcal{D}
    =
    \sqrt{
        \rho^2+\rho'^2
        -2\rho\rho'\cos\vartheta
        +
        (\zeta-\zeta')^2
    },
    \label{eq:app-dimensionless-distance}
\end{equation}
from which the dimensionless Green kernel follows as
\begin{equation}
    \mathcal{G}_m
    (\rho,\zeta,\rho',\zeta',\Omega)
    =
    \int_0^{2\pi}
    \dd\vartheta\,
    \frac{
        \exp\!\left[
            \ii\left(
                \sqrt{\epsilon_{\mathrm b}}\,
                \Omega\mathcal{D}
                -
                m\vartheta
            \right)
        \right]
    }{
        4\pi\mathcal{D}
    }.
    \label{eq:app-dimensionless-green-kernel}
\end{equation}
Its convolution with the finite-width edge profile is
\begin{equation}
    \begin{aligned}
        &\mathcal{G}_m^{(\alpha)} (\rho,\zeta,\Omega) = \int_0^1 \rho'\dd\rho'\, f_\alpha(1-\rho') \\
        &\quad {}\mathcal{G}_m (\rho,\zeta,\rho',0,\Omega).
    \end{aligned}
    \label{eq:app-dimensionless-edge-green-kernel}
\end{equation}

The dimensionless cylindrical components of the vector potential are
\begin{align}
    \overline{A}_r &= \frac{1}{2} \left[ \rho^{|m+1|}a_+ + \rho^{|m-1|}a_- \right], \label{eq:app-dimensionless-radial-potential} \\
    \overline{A}_{\varphi} &= \frac{1}{2\ii} \left[ \rho^{|m+1|}a_+ - \rho^{|m-1|}a_- \right], \label{eq:app-dimensionless-azimuthal-potential}
\end{align}
from which the dimensionless magnetic field
\begin{equation}
    \overline{B}_z
    =
    \frac{\overline{A}_{\varphi}}{\rho}
    +
    \partial_\rho\overline{A}_{\varphi}
    -
    \frac{\ii m}{\rho}\overline{A}_r
    \label{eq:app-dimensionless-magnetic-field}
\end{equation}
and the circular Green sources
\begin{equation}
    \mathcal{S}_{\pm}
    =
    \ii m\rho^{|m|-1}\phi
    -
    \ii\Omega\overline{A}_{\varphi}
    \mp
    \Omega\overline{A}_r
    \mp
    \ii\partial_\rho
    \left[
        \rho^{|m|}\phi
    \right]
    \label{eq:app-dimensionless-source}
\end{equation}
are obtained.

Finally, the dimensionless edge factors entering the continuity
equation are
\begin{align}
    B^\alpha &= \int_\varGamma \rho'\,\dd\rho'\, f_\alpha(1-\rho'), \label{eq:app-dimensionless-edge-factor-b} \\
    C^\alpha &= \int_\varGamma \dd\rho'\, f_\alpha(1-\rho'). \label{eq:app-dimensionless-edge-factor-c}
\end{align}
With these definitions, the inhomogeneous Maxwell equations reduce to
the coupled integral equations
\begin{equation}
    \begin{aligned}
        &\rho^{|m|} \phi(\rho,\zeta) = \mathcal{G}_m^{(\alpha)} (\rho,\zeta,\Omega) \Lambda \\
        &\quad {}- \frac{\gamma_H}{\epsilon_{\mathrm b}} \int_0^1 \rho'\dd\rho'\, \chi_\alpha(\rho') \mathcal{G}_m (\rho,\zeta,\rho',0,\Omega) \overline{B}_z(\rho',0)
    \end{aligned}
    \label{eq:paper-dimensionless-scalar}
\end{equation}
and
\begin{equation}
    \begin{aligned}
        \rho^{|m\pm1|} a_\pm(\rho,\zeta)
            &= \gamma_H \int_0^1 \rho'\dd\rho'\,\chi_\alpha(\rho') \\
        &\quad \times \mathcal{G}_{m\pm1}(\rho,\zeta,\rho',0,\Omega)\mathcal{S}_\pm(\rho',0) \\
        &\quad {}\pm \ii\epsilon_{\mathrm b}\nu\mathcal{G}_{m\pm1}^{(\alpha)}(\rho,\zeta,\Omega)\Lambda,
    \end{aligned}
    \label{eq:paper-dimensionless-vector}
\end{equation}
while the harmonic form of the effective edge continuity equation is
\begin{equation}
    \begin{aligned}
        &\left(m\nu C^\alpha-\Omega B^\alpha\right)\Lambda
            + \frac{\gamma_H}{\epsilon_{\mathrm b}}\int_\varGamma \dd\rho\,f_\alpha(1-\rho) \\
        &\quad \times \left[\Omega\rho\overline{A}_\varphi(\rho,0)-m\rho^{|m|}\phi(\rho,0)\right]=0.
    \end{aligned}
    \label{eq:paper-dimensionless-edge}
\end{equation}
Although automatically satisfied by solutions of the inhomogeneous
wave equations for continuous conserved sources, the generalized
Lorenz gauge is retained explicitly as a consistency condition in the
present effective model,
\begin{equation}
    \begin{aligned}
        &\frac{1}{\rho} \partial_\rho \left[ \rho\overline{A}_r(\rho,\zeta) \right] + \frac{\ii m}{\rho} \overline{A}_{\varphi}(\rho,\zeta) \\
        &\quad {}- \ii\epsilon_{\mathrm b}\Omega \rho^{|m|}\phi(\rho,\zeta) = 0.
    \end{aligned}
    \label{eq:paper-dimensionless-lorenz}
\end{equation}

\section{Numerical solution and resonance scales}
\label{app:twgm-numerics}

\subsection{Discretization and resonance search}
\label{sec:numerical-method}

We expand the radial potentials \(\phi,a_+,a_-\) in Chebyshev
polynomials of the first kind~\cite{Boyd2001} and retain the edge
amplitude \(\Lambda\) as a single scalar unknown. Inserting these
expansions into
Eqs.~\eqref{eq:paper-dimensionless-scalar}--\eqref{eq:paper-dimensionless-lorenz}
and discretizing the radial coordinate reduces the self-consistency
problem for each angular mode \(m\) to
\begin{equation}
    M_m(\Omega)\vect{c}
    =
    0,
    \label{eq:paper-discrete-matrix-system}
\end{equation}
where \(\vect{c}\) collects the expansion coefficients of the dimensionless potentials,
together with the edge~amplitude~\(\Lambda\).

To prevent the spatially sampled field equations from dominating the
single edge-continuity equation, we introduce the normalized residual
matrix
\begin{equation}
    \widetilde{M}_m(\Omega)
    =
    W_{\mathrm{RMS}}M_m(\Omega),
    \label{eq:paper-normalized-residual-matrix}
\end{equation}
using a weighted least-squares normalization~\cite{Bjorck1996}, in which
each residual block is scaled by the inverse square root of its number
of equations. The arbitrary overall mode normalization is then fixed
implicitly through
\begin{equation}
    \min_{\|\vect{c}\|_2=1}
    \left\|
        \widetilde{M}_m(\Omega)\vect{c}
    \right\|_2
    =
    \sigma_{\min}
    \left[
        \widetilde{M}_m(\Omega)
    \right],
    \label{eq:paper-smallest-singular-value}
\end{equation}
\begingroup
\rightskip=0pt plus 1.5em
so that eigenfrequencies appear as minima of
\(\sigma_{\min}[\widetilde{M}_m(\Omega)]\), while the corresponding
coefficient vector is given by the associated right singular vector.\par
\endgroup

To resolve frequencies and damping rates across multiple orders of
magnitude, we parameterize
\begin{equation}
    \Omega
    =
    10^u
    \left(
        s
        -
        10^v \, \ii
    \right).
    \label{eq:paper-logarithmic-frequency-parametrization}
\end{equation}
With the convention \(\e^{\ii(m\varphi-\omega t)}\), decaying modes have \(	\Im(\Omega)<0\).
Complex conjugation maps an eigenmode
\((m,\Omega)\) to the physically equivalent solution
\((-m,-\Omega^*)\), so that the sign \(s=-1\) can be fixed without loss of
generality. Candidate modes are identified by scans in the
\((u,v)\)-plane and subsequently refined by derivative-free local
optimization~\cite{Powell1964}.
The logarithmic singularities of the
Green integrals are isolated analytically, leaving only finite
remainders for numerical integration, as detailed in
Appendix~\ref{app:treatment-improper-integrals}. The numerical main
study uses the representative parameters
\(\alpha=10^{-3}\), \(\nu=-10^{-3}\), and
\(\epsilon_{\mathrm b}=10\), consistent with characteristic values for
QAH systems~\cite{Qiu2022,Pertsova2016,Martinez2024}. The sign of
\(\nu\) follows from the bulk--edge correspondence
\(n_\uparrow-n_\downarrow=-C\)~\cite{Vanderbilt2018}, where
\(n_\uparrow\) and \(n_\downarrow\) denote the numbers of edge-state
dispersion branches with positive and negative slope, respectively, so
that \(C>0\) implies \(v_{\mathrm{edge}}<0\).

\subsection{Logarithmic singularity of the Green kernel
\texorpdfstring{$\mathcal{G}_m$}{Gm}}
\label{sec:logarithmic-singularity-green-kernel}

\textit{Proof.}
For coincident normal coordinates \(\zeta=\zeta'=0\), the
dimensionless Green kernel is
\begin{equation}
    \mathcal{G}_m
    (\rho,0,\rho',0,\Omega)
    =
    \int_0^{2\pi}
    \dd\vartheta\,
    \frac{
        \exp\!\left[
            \ii\left(
                \sqrt{\epsilon_{\mathrm b}}\,
                \Omega\mathcal{D}
                -
                m\vartheta
            \right)
        \right]
    }{
        4\pi\mathcal{D}
    },
    \label{eq:app-green-singularity-kernel}
\end{equation}
with the dimensionless propagation distance
\begin{equation}
    \mathcal{D}^2
    =
    \rho^2
    +
    \rho'^2
    -
    2\rho\rho'\cos\vartheta.
    \label{eq:app-green-singularity-distance}
\end{equation}
A divergence can occur only when
\(\rho'\to\rho\) and \(\vartheta\to0\) simultaneously. Writing
\(h=\rho'-\rho\), the local propagation distance satisfies
\begin{equation}
    \mathcal{D}^2
    \approx
    h^2
    +
    \rho\rho'\vartheta^2.
    \label{eq:app-green-singularity-distance-expansion}
\end{equation}
The phase factor approaches unity in this limit and contributes only
finite corrections, so that the singular part becomes
\begin{equation}
    \begin{aligned}
        &\int_{-\delta}^{\delta} \frac{ \dd\vartheta }{ 4\pi \sqrt{ h^2+\rho\rho'\vartheta^2 } } \\
        &\quad {}= \frac{1}{ 2\pi\sqrt{\rho\rho'} } \operatorname{arsinh} \left( \frac{ \sqrt{\rho\rho'}\,\delta }{ |h| } \right),
    \end{aligned}
    \label{eq:app-green-singularity-local-integral}
\end{equation}
where \(0<\delta\ll1\). Using
\(\operatorname{arsinh}x=\ln(2x)+\mathcal{O}(x^{-2})\) for
\(x\to\infty\) then gives
\begin{equation}
    \begin{aligned}
        \mathcal{G}_m (\rho,0,\rho',0,\Omega) &= -\frac{ \ln|\rho'-\rho| }{ 2\pi\sqrt{\rho\rho'} } \\
        &\quad {}+ \mathcal{G}_m^{\mathrm{reg}} (\rho,0,\rho',0,\Omega),
    \end{aligned}
    \label{eq:app-green-singularity-result}
\end{equation}
with \(\mathcal{G}_m^{\mathrm{reg}}\) remaining finite for
\(\rho'\to\rho\).
\hfill\(\square\)

\subsection{Treatment of improper integrals}
\label{app:treatment-improper-integrals}

The Green representation contains improper integrals of the form
\begin{equation}
    I
    =
    \int_a^b
    \dd\rho'\,
    F(\rho')
    \mathcal{G}_m
    (\rho,0,\rho',0,\Omega),
    \label{eq:app-improper-green-integral}
\end{equation}
for which the limit \(\rho'\to\rho\) is logarithmically singular. As
shown in \mbox{Appendix~\ref{sec:logarithmic-singularity-green-kernel}}, the
kernel can be decomposed as
\begin{equation}
    \begin{aligned}
        \mathcal{G}_m (\rho,0,\rho',0,\Omega) &= S(\rho,\rho') \ln\left|\rho'-\rho\right| \\
        &\quad {}+ \mathcal{G}_m^{\mathrm{reg}} (\rho,0,\rho',0,\Omega),
    \end{aligned}
    \label{eq:app-green-kernel-log-decomposition}
\end{equation}
where
\begin{equation}
    S(\rho,\rho')
    =
    -\frac{1}{2\pi\sqrt{\rho\rho'}}
    \label{eq:app-green-kernel-log-coefficient}
\end{equation}
and \(\mathcal{G}_m^{\mathrm{reg}}\) remains finite for
\(\rho'\to\rho\). Adding and subtracting
\(S(\rho,\rho)F(\rho)\) therefore gives
\begin{align}
    I
    ={}&
    S(\rho,\rho)F(\rho)
    \int_a^b
    \dd\rho'\,
    \ln\left|\rho'-\rho\right|
    \notag\\
    &+
    \int_a^b
    \dd\rho'\,
    \left[
        S(\rho,\rho')F(\rho')
        -
        S(\rho,\rho)F(\rho)
    \right]
    \ln\left|\rho'-\rho\right|
    \notag\\
    &+
    \int_a^b
    \dd\rho'\,
    F(\rho')
    \mathcal{G}_m^{\mathrm{reg}}
    (\rho,0,\rho',0,\Omega).
    \label{eq:app-improper-green-decomposition}
\end{align}
For \(\rho\in(a,b)\), the first contribution is evaluated analytically
through
\begin{equation}
    \begin{aligned}
        &\int_a^b \dd\rho'\, \ln\left|\rho'-\rho\right| \\
        &\quad {}= (\rho-a)\ln(\rho-a) + (b-\rho)\ln(b-\rho) + a-b,
    \end{aligned}
    \label{eq:app-analytic-logarithmic-integral}
\end{equation}
while the second remains finite because
\begin{equation}
    S(\rho,\rho')F(\rho')
    -
    S(\rho,\rho)F(\rho)
    =
    \mathcal{O}(\rho'-\rho).
    \label{eq:app-regularized-logarithmic-integrand}
\end{equation}
The logarithmically singular contribution can therefore be treated
analytically, leaving only finite terms for numerical~integration.

The same singular structure shows why the sharp-edge limit
\(f_\alpha(1-\rho)\to\delta(1-\rho)\) for \(\alpha\to0\) is
unphysical. In this limit, the edge convolution \(\mathcal{G}_m^{(\alpha)}\) approaches the bare
Green kernel at \(\rho'=1\), producing a logarithmically divergent
self-field as \(\rho\to1\). A finite radial extent of the edge charge
regularizes this singular self-interaction in three-dimensional
electrodynamics~\cite{deSousa2025}.

\subsection{Wavelength and edge-magnetoplasmon dispersion}
\label{app:frequency-scales}

The background wavelength is \(\lambda_{\mathrm b}=2\pi/|\Re(k_{\mathrm b})|\).
With \(\Omega=\omega R/c\), its ratio to the disk radius is
\begin{equation}
\frac{\lambda_{\mathrm b}}{R}
=
\frac{2\pi}{
\sqrt{\epsilon_{\mathrm b}}
|\Re(\Omega)|
}.
\label{eq:twgm-background-wavelength}
\end{equation}
For the \(m=+1\) TWGM, the computed frequency
\(\Re(\Omega)=-0.002749456\) and \(\epsilon_{\mathrm b}=10\) give
\(\lambda_{\mathrm b}/R\approx722.66\).
The EMP dispersion contains a term proportional to the edge wavenumber
\(m/R\) times \(\ln[R/(|m|w)]\)~\cite{Volkov1988,Martinez2024}.
For a fixed \(m>0\), setting \(w\propto\alpha R\) absorbs the proportionality
factor and the \(m\)-dependent constant into a non-universal offset
\(\Delta_\Omega\). On the negative-real-frequency branch for \(C=1\), with
\(\sigma_H=e^2/h\), this gives
\begin{equation}
    \Re(\Omega)
    =
    -\frac{2m\sigma_H}{\epsilon_{\mathrm b}c}
    \ln\!\left(\frac{1}{\alpha}\right)
    +
    \Delta_\Omega.
    \label{eq:paper-emp-alpha-dispersion}
\end{equation}
For \(m=+1\) and \(\epsilon_{\mathrm b}=10\), the predicted coefficient of
\(\ln(1/\alpha)\) is \(-2.32\times10^{-4}\). Fitting the numerical
frequencies in Fig.~\ref{fig:twgm-alpha-eigenfrequencies}(a) with a free
intercept gives
\begin{equation}
    \Re(\Omega)
    =
    -2.28\times10^{-4}
    \ln\!\left(\frac{1}{\alpha}\right)
    +
    \Delta_\Omega^{\mathrm{fit}}.
    \label{eq:paper-twgm-alpha-fit}
\end{equation}

\bibliography{references}

\begin{thebibliography}{50}%
\makeatletter
\providecommand \@ifxundefined [1]{%
 \@ifx{#1\undefined}
}%
\providecommand \@ifnum [1]{%
 \ifnum #1\expandafter \@firstoftwo
 \else \expandafter \@secondoftwo
 \fi
}%
\providecommand \@ifx [1]{%
 \ifx #1\expandafter \@firstoftwo
 \else \expandafter \@secondoftwo
 \fi
}%
\providecommand \natexlab [1]{#1}%
\providecommand \enquote  [1]{``#1''}%
\providecommand \bibnamefont  [1]{#1}%
\providecommand \bibfnamefont [1]{#1}%
\providecommand \citenamefont [1]{#1}%
\providecommand \href@noop [0]{\@secondoftwo}%
\providecommand \href [0]{\begingroup \@sanitize@url \@href}%
\providecommand \@href[1]{\@@startlink{#1}\@@href}%
\providecommand \@@href[1]{\endgroup#1\@@endlink}%
\providecommand \@sanitize@url [0]{\catcode `\\12\catcode `\$12\catcode
  `\&12\catcode `\#12\catcode `\^12\catcode `\_12\catcode `\%12\relax}%
\providecommand \@@startlink[1]{}%
\providecommand \@@endlink[0]{}%
\providecommand \url  [0]{\begingroup\@sanitize@url \@url }%
\providecommand \@url [1]{\endgroup\@href {#1}{\urlprefix }}%
\providecommand \urlprefix  [0]{URL }%
\providecommand \Eprint [0]{\href }%
\providecommand \doibase [0]{https://doi.org/}%
\providecommand \selectlanguage [0]{\@gobble}%
\providecommand \bibinfo  [0]{\@secondoftwo}%
\providecommand \bibfield  [0]{\@secondoftwo}%
\providecommand \translation [1]{[#1]}%
\providecommand \BibitemOpen [0]{}%
\providecommand \bibitemStop [0]{}%
\providecommand \bibitemNoStop [0]{.\EOS\space}%
\providecommand \EOS [0]{\spacefactor3000\relax}%
\providecommand \BibitemShut  [1]{\csname bibitem#1\endcsname}%
\let\auto@bib@innerbib\@empty
\bibitem [{\citenamefont {Poincar{\'e}}(1890)}]{Poincare1890ThreeBody}%
  \BibitemOpen
  \bibfield  {author} {\bibinfo {author} {\bibfnamefont {H.}~\bibnamefont
  {Poincar{\'e}}},\ }\bibfield  {title} {\bibinfo {title} {Sur le probl{\`e}me
  des trois corps et les {\'e}quations de la dynamique},\ }\href@noop {}
  {\bibfield  {journal} {\bibinfo  {journal} {Acta Mathematica}\ }\textbf
  {\bibinfo {volume} {13}},\ \bibinfo {pages} {1} (\bibinfo {year}
  {1890})}\BibitemShut {NoStop}%
\bibitem [{\citenamefont {Poincar{\'e}}(1899)}]{Poincare1892Methods}%
  \BibitemOpen
  \bibfield  {author} {\bibinfo {author} {\bibfnamefont {H.}~\bibnamefont
  {Poincar{\'e}}},\ }\href@noop {} {\emph {\bibinfo {title} {Les m{\'e}thodes
  nouvelles de la m{\'e}canique c{\'e}leste}}}\ (\bibinfo  {publisher}
  {Gauthier-Villars},\ \bibinfo {address} {Paris},\ \bibinfo {year}
  {1892--1899})\ \bibinfo {note} {three volumes}\BibitemShut {NoStop}%
\bibitem [{\citenamefont {Liapounoff}(1907)}]{Lyapunov1907Stability}%
  \BibitemOpen
  \bibfield  {author} {\bibinfo {author} {\bibfnamefont {A.}~\bibnamefont
  {Liapounoff}},\ }\bibfield  {title} {\bibinfo {title} {Probl{\`e}me
  g{\'e}n{\'e}ral de la stabilit{\'e} du mouvement},\ }\href@noop {} {\bibfield
   {journal} {\bibinfo  {journal} {Annales de la Facult{\'e} des Sciences de
  Toulouse}\ }\bibinfo {series} {2},\ \textbf {\bibinfo {volume} {9}},\
  \bibinfo {pages} {203} (\bibinfo {year} {1907})}\BibitemShut {NoStop}%
\bibitem [{\citenamefont {Lorenz}(1963)}]{Lorenz1963Deterministic}%
  \BibitemOpen
  \bibfield  {author} {\bibinfo {author} {\bibfnamefont {E.~N.}\ \bibnamefont
  {Lorenz}},\ }\bibfield  {title} {\bibinfo {title} {Deterministic nonperiodic
  flow},\ }\href {https://doi.org/10.1175/1520-0469(1963)020<0130:DNF>2.0.CO;2}
  {\bibfield  {journal} {\bibinfo  {journal} {Journal of the Atmospheric
  Sciences}\ }\textbf {\bibinfo {volume} {20}},\ \bibinfo {pages} {130}
  (\bibinfo {year} {1963})}\BibitemShut {NoStop}%
\bibitem [{\citenamefont {Feigenbaum}(1978)}]{Feigenbaum1978Quantitative}%
  \BibitemOpen
  \bibfield  {author} {\bibinfo {author} {\bibfnamefont {M.~J.}\ \bibnamefont
  {Feigenbaum}},\ }\bibfield  {title} {\bibinfo {title} {Quantitative
  universality for a class of nonlinear transformations},\ }\href
  {https://doi.org/10.1007/BF01020332} {\bibfield  {journal} {\bibinfo
  {journal} {Journal of Statistical Physics}\ }\textbf {\bibinfo {volume}
  {19}},\ \bibinfo {pages} {25} (\bibinfo {year} {1978})}\BibitemShut {NoStop}%
\bibitem [{\citenamefont {Ruelle}\ and\ \citenamefont
  {Takens}(1971)}]{RuelleTakens1971Turbulence}%
  \BibitemOpen
  \bibfield  {author} {\bibinfo {author} {\bibfnamefont {D.}~\bibnamefont
  {Ruelle}}\ and\ \bibinfo {author} {\bibfnamefont {F.}~\bibnamefont
  {Takens}},\ }\bibfield  {title} {\bibinfo {title} {On the nature of
  turbulence},\ }\href {https://doi.org/10.1007/BF01646553} {\bibfield
  {journal} {\bibinfo  {journal} {Communications in Mathematical Physics}\
  }\textbf {\bibinfo {volume} {20}},\ \bibinfo {pages} {167} (\bibinfo {year}
  {1971})}\BibitemShut {NoStop}%
\bibitem [{\citenamefont {Bunimovich}(2007)}]{Bunimovich}%
  \BibitemOpen
  \bibfield  {author} {\bibinfo {author} {\bibfnamefont {L.}~\bibnamefont
  {Bunimovich}},\ }\bibfield  {title} {\bibinfo {title} {Dynamical billiards},\
  }\href {https://doi.org/10.4249/scholarpedia.1813} {\bibfield  {journal}
  {\bibinfo  {journal} {Scholarpedia}\ }\textbf {\bibinfo {volume} {2}},\
  \bibinfo {pages} {1813} (\bibinfo {year} {2007})},\ \bibinfo {note} {revision
  \#91212}\BibitemShut {NoStop}%
\bibitem [{\citenamefont {Poincaré}(1912)}]{poincare1912sur}%
  \BibitemOpen
  \bibfield  {author} {\bibinfo {author} {\bibfnamefont {H.}~\bibnamefont
  {Poincaré}},\ }\bibfield  {title} {\bibinfo {title} {Sur un théorème de
  géométrie},\ }\href {https://doi.org/10.1007/bf03015314} {\bibfield
  {journal} {\bibinfo  {journal} {Rendiconti del Circolo Matematico di
  Palermo}\ }\textbf {\bibinfo {volume} {33}},\ \bibinfo {pages} {375}
  (\bibinfo {year} {1912})}\BibitemShut {NoStop}%
\bibitem [{\citenamefont {Birkhoff}(1913)}]{birkhoff1913proof}%
  \BibitemOpen
  \bibfield  {author} {\bibinfo {author} {\bibfnamefont {G.~D.}\ \bibnamefont
  {Birkhoff}},\ }\bibfield  {title} {\bibinfo {title} {Proof of poincaré’s
  geometric theorem},\ }\href
  {https://doi.org/10.1090/s0002-9947-1913-1500933-9} {\bibfield  {journal}
  {\bibinfo  {journal} {Transactions of the American Mathematical Society}\
  }\textbf {\bibinfo {volume} {14}},\ \bibinfo {pages} {14} (\bibinfo {year}
  {1913})}\BibitemShut {NoStop}%
\bibitem [{\citenamefont {Birkhoff}(1926)}]{birkhoff1926extension}%
  \BibitemOpen
  \bibfield  {author} {\bibinfo {author} {\bibfnamefont {G.~D.}\ \bibnamefont
  {Birkhoff}},\ }\bibfield  {title} {\bibinfo {title} {An extension of
  poincaré’s last geometric theorem},\ }\href
  {https://doi.org/10.1007/bf02559515} {\bibfield  {journal} {\bibinfo
  {journal} {Acta Mathematica}\ }\textbf {\bibinfo {volume} {47}},\ \bibinfo
  {pages} {297} (\bibinfo {year} {1926})}\BibitemShut {NoStop}%
\bibitem [{\citenamefont {Kolmogorov}(1954)}]{Kolmogorov1954Conservation}%
  \BibitemOpen
  \bibfield  {author} {\bibinfo {author} {\bibfnamefont {A.~N.}\ \bibnamefont
  {Kolmogorov}},\ }\bibfield  {title} {\bibinfo {title} {On the conservation of
  conditionally periodic motions under a small change in the hamiltonian
  function},\ }\href@noop {} {\bibfield  {journal} {\bibinfo  {journal}
  {Doklady Akademii Nauk SSSR}\ }\textbf {\bibinfo {volume} {98}},\ \bibinfo
  {pages} {527} (\bibinfo {year} {1954})},\ \bibinfo {note} {original paper in
  Russian}\BibitemShut {NoStop}%
\bibitem [{\citenamefont {Arnold}(1989)}]{arnold1989mathematical}%
  \BibitemOpen
  \bibfield  {author} {\bibinfo {author} {\bibfnamefont {V.}~\bibnamefont
  {Arnold}},\ }\href@noop {} {\emph {\bibinfo {title} {Mathematical methods of
  classical mechanics}}},\ Vol.~\bibinfo {volume} {60}\ (\bibinfo  {publisher}
  {Springer},\ \bibinfo {year} {1989})\BibitemShut {NoStop}%
\bibitem [{\citenamefont {Moser}(1962)}]{Moser1962InvariantCurves}%
  \BibitemOpen
  \bibfield  {author} {\bibinfo {author} {\bibfnamefont {J.}~\bibnamefont
  {Moser}},\ }\bibfield  {title} {\bibinfo {title} {On invariant curves of
  area-preserving mappings of an annulus},\ }\href@noop {} {\bibfield
  {journal} {\bibinfo  {journal} {Nachrichten der Akademie der Wissenschaften
  in G{\"o}ttingen, Mathematisch-Physikalische Klasse}\ ,\ \bibinfo {pages}
  {1}} (\bibinfo {year} {1962})}\BibitemShut {NoStop}%
\bibitem [{\citenamefont {Lichtenberg}\ and\ \citenamefont
  {Lieberman}(1992)}]{liebermannlichtenbergspringer1970}%
  \BibitemOpen
  \bibfield  {author} {\bibinfo {author} {\bibfnamefont {A.}~\bibnamefont
  {Lichtenberg}}\ and\ \bibinfo {author} {\bibfnamefont {M.~A.}\ \bibnamefont
  {Lieberman}},\ }\href@noop {} {\emph {\bibinfo {title} {Regular and Chaotic
  Dynamics}}}\ (\bibinfo  {publisher} {Springer},\ \bibinfo {address} {New
  York},\ \bibinfo {year} {1992})\BibitemShut {NoStop}%
\bibitem [{\citenamefont {Goldstein}(1980)}]{goldstein:mechanics}%
  \BibitemOpen
  \bibfield  {author} {\bibinfo {author} {\bibfnamefont {H.}~\bibnamefont
  {Goldstein}},\ }\href@noop {} {\emph {\bibinfo {title} {Classical
  Mechanics}}}\ (\bibinfo  {publisher} {Addison-Wesley},\ \bibinfo {year}
  {1980})\BibitemShut {NoStop}%
\bibitem [{\citenamefont {Ott}(2002)}]{Ott2002Chaos}%
  \BibitemOpen
  \bibfield  {author} {\bibinfo {author} {\bibfnamefont {E.}~\bibnamefont
  {Ott}},\ }\href {https://doi.org/10.1017/CBO9780511803260} {\emph {\bibinfo
  {title} {Chaos in Dynamical Systems}}},\ \bibinfo {edition} {2nd}\ ed.\
  (\bibinfo  {publisher} {Cambridge University Press},\ \bibinfo {address}
  {Cambridge},\ \bibinfo {year} {2002})\BibitemShut {NoStop}%
\bibitem [{\citenamefont
  {Smilansky}(1992)}]{Smilansky1992ClassicalQuantumScattering}%
  \BibitemOpen
  \bibfield  {author} {\bibinfo {author} {\bibfnamefont {U.}~\bibnamefont
  {Smilansky}},\ }\bibfield  {title} {\bibinfo {title} {The classical and
  quantum theory of chaotic scattering},\ }in\ \href@noop {} {\emph {\bibinfo
  {booktitle} {Chaos and Quantum Physics}}},\ \bibinfo {series and number} {Les
  Houches, Session LII, 1989},\ \bibinfo {editor} {edited by\ \bibinfo {editor}
  {\bibfnamefont {M.-J.}\ \bibnamefont {Giannoni}}, \bibinfo {editor}
  {\bibfnamefont {A.}~\bibnamefont {Voros}},\ and\ \bibinfo {editor}
  {\bibfnamefont {J.}~\bibnamefont {Zinn-Justin}}}\ (\bibinfo  {publisher}
  {North-Holland},\ \bibinfo {year} {1992})\BibitemShut {NoStop}%
\bibitem [{\citenamefont {Doron}\ and\ \citenamefont
  {Smilansky}(1992{\natexlab{a}})}]{DoronSmilansky1992ChaoticSpectroscopy}%
  \BibitemOpen
  \bibfield  {author} {\bibinfo {author} {\bibfnamefont {E.}~\bibnamefont
  {Doron}}\ and\ \bibinfo {author} {\bibfnamefont {U.}~\bibnamefont
  {Smilansky}},\ }\bibfield  {title} {\bibinfo {title} {Chaotic spectroscopy},\
  }\href@noop {} {\bibfield  {journal} {\bibinfo  {journal} {Chaos}\ }\textbf
  {\bibinfo {volume} {2}},\ \bibinfo {pages} {117} (\bibinfo {year}
  {1992}{\natexlab{a}})}\BibitemShut {NoStop}%
\bibitem [{\citenamefont {Doron}\ and\ \citenamefont
  {Smilansky}(1992{\natexlab{b}})}]{DoronSmilansky1992SemiclassicalBilliards}%
  \BibitemOpen
  \bibfield  {author} {\bibinfo {author} {\bibfnamefont {E.}~\bibnamefont
  {Doron}}\ and\ \bibinfo {author} {\bibfnamefont {U.}~\bibnamefont
  {Smilansky}},\ }\bibfield  {title} {\bibinfo {title} {Semiclassical
  quantization of chaotic billiards: A scattering theory approach},\ }\href
  {https://doi.org/10.1088/0951-7715/5/5/003} {\bibfield  {journal} {\bibinfo
  {journal} {Nonlinearity}\ }\textbf {\bibinfo {volume} {5}},\ \bibinfo {pages}
  {1055} (\bibinfo {year} {1992}{\natexlab{b}})}\BibitemShut {NoStop}%
\bibitem [{\citenamefont {Akkermans}\ and\ \citenamefont
  {Montambaux}(2011)}]{akkermansbuch}%
  \BibitemOpen
  \bibfield  {author} {\bibinfo {author} {\bibfnamefont {E.}~\bibnamefont
  {Akkermans}}\ and\ \bibinfo {author} {\bibfnamefont {G.}~\bibnamefont
  {Montambaux}},\ }\href@noop {} {\emph {\bibinfo {title} {Mesoscopic Physics
  of Electrons and Photons}}}\ (\bibinfo  {publisher} {Cambridge Universtiy
  Press},\ \bibinfo {year} {2011})\BibitemShut {NoStop}%
\bibitem [{\citenamefont {Vahala}(2004)}]{VahalaBook}%
  \BibitemOpen
  \bibfield  {author} {\bibinfo {author} {\bibfnamefont {K.}~\bibnamefont
  {Vahala}},\ }\href {https://doi.org/10.1142/5485} {\emph {\bibinfo {title}
  {Optical Microcavities}}}\ (\bibinfo  {publisher} {World Scientific},\
  \bibinfo {year} {2004})\BibitemShut {NoStop}%
\bibitem [{\citenamefont {McCann}\ and\ \citenamefont
  {Koshino}(2013)}]{revgraphMcCann}%
  \BibitemOpen
  \bibfield  {author} {\bibinfo {author} {\bibfnamefont {E.}~\bibnamefont
  {McCann}}\ and\ \bibinfo {author} {\bibfnamefont {M.}~\bibnamefont
  {Koshino}},\ }\bibfield  {title} {\bibinfo {title} {The electronic properties
  of bilayer graphene},\ }\href {https://doi.org/10.1088/0034-4885/76/5/056503}
  {\bibfield  {journal} {\bibinfo  {journal} {Reports on Progress in Physics}\
  }\textbf {\bibinfo {volume} {76}},\ \bibinfo {pages} {056503} (\bibinfo
  {year} {2013})}\BibitemShut {NoStop}%
\bibitem [{\citenamefont {Peskin}\ and\ \citenamefont
  {Schroeder}(1995)}]{PeskinSchroeder1995}%
  \BibitemOpen
  \bibfield  {author} {\bibinfo {author} {\bibfnamefont {M.~E.}\ \bibnamefont
  {Peskin}}\ and\ \bibinfo {author} {\bibfnamefont {D.~V.}\ \bibnamefont
  {Schroeder}},\ }\href {https://doi.org/10.1201/9780429503559} {\emph
  {\bibinfo {title} {An Introduction to Quantum Field Theory}}}\ (\bibinfo
  {publisher} {Addison-Wesley},\ \bibinfo {year} {1995})\BibitemShut {NoStop}%
\bibitem [{\citenamefont {Weinberg}(1995)}]{Weinberg1995}%
  \BibitemOpen
  \bibfield  {author} {\bibinfo {author} {\bibfnamefont {S.}~\bibnamefont
  {Weinberg}},\ }\href {https://doi.org/10.1017/CBO9781139644167} {\emph
  {\bibinfo {title} {The Quantum Theory of Fields, Volume 1: Foundations}}}\
  (\bibinfo  {publisher} {Cambridge University Press},\ \bibinfo {year}
  {1995})\BibitemShut {NoStop}%
\bibitem [{\citenamefont {Schwartz}(2013)}]{Schwartz2013}%
  \BibitemOpen
  \bibfield  {author} {\bibinfo {author} {\bibfnamefont {M.~D.}\ \bibnamefont
  {Schwartz}},\ }\href {https://doi.org/10.1017/9781139540940} {\emph {\bibinfo
  {title} {Quantum Field Theory and the Standard Model}}}\ (\bibinfo
  {publisher} {Cambridge University Press},\ \bibinfo {year}
  {2013})\BibitemShut {NoStop}%
\bibitem [{\citenamefont {Wiersig}\ and\ \citenamefont
  {Hentschel}(2008)}]{limacon}%
  \BibitemOpen
  \bibfield  {author} {\bibinfo {author} {\bibfnamefont {J.}~\bibnamefont
  {Wiersig}}\ and\ \bibinfo {author} {\bibfnamefont {M.}~\bibnamefont
  {Hentschel}},\ }\bibfield  {title} {\bibinfo {title} {Combining directional
  light output and ultralow loss in deformed microdisks},\ }\href
  {https://doi.org/10.1103/PhysRevLett.100.033901} {\bibfield  {journal}
  {\bibinfo  {journal} {Phys. Rev. Lett.}\ }\textbf {\bibinfo {volume} {100}},\
  \bibinfo {pages} {033901} (\bibinfo {year} {2008})}\BibitemShut {NoStop}%
\bibitem [{\citenamefont {Wiersig}\ \emph {et~al.}(2011)\citenamefont
  {Wiersig}, \citenamefont {Unterhinninghofen}, \citenamefont {Song},
  \citenamefont {Cao}, \citenamefont {Hentschel},\ and\ \citenamefont
  {Shinohara}}]{revunidir1}%
  \BibitemOpen
  \bibfield  {author} {\bibinfo {author} {\bibfnamefont {J.}~\bibnamefont
  {Wiersig}}, \bibinfo {author} {\bibfnamefont {J.}~\bibnamefont
  {Unterhinninghofen}}, \bibinfo {author} {\bibfnamefont {Q.}~\bibnamefont
  {Song}}, \bibinfo {author} {\bibfnamefont {H.}~\bibnamefont {Cao}}, \bibinfo
  {author} {\bibfnamefont {M.}~\bibnamefont {Hentschel}},\ and\ \bibinfo
  {author} {\bibfnamefont {S.}~\bibnamefont {Shinohara}},\ }\bibinfo {title}
  {Review on unidirectional light emission from ultralow-loss modes in deformed
  microdisks},\ in\ \href {https://doi.org/10.2174/978160805236311101010109}
  {\emph {\bibinfo {booktitle} {Trends in Nano- and Micro-Cavities}}},\
  \bibinfo {editor} {edited by\ \bibinfo {editor} {\bibfnamefont {K.~A.}\
  \bibnamefont {O'Dae~Kwon}, \bibfnamefont {Byoungho~Lee}}}\ (\bibinfo
  {publisher} {Bentham Science Publisher},\ \bibinfo {year} {2011})\ p.\
  \bibinfo {pages} {109}\BibitemShut {NoStop}%
\bibitem [{\citenamefont {Jiang}\ \emph {et~al.}(2016)\citenamefont {Jiang},
  \citenamefont {Zou}, \citenamefont {Wang}, \citenamefont {Gong},\ and\
  \citenamefont {Xiao}}]{revunidir2}%
  \BibitemOpen
  \bibfield  {author} {\bibinfo {author} {\bibfnamefont {X.-F.}\ \bibnamefont
  {Jiang}}, \bibinfo {author} {\bibfnamefont {C.-L.}\ \bibnamefont {Zou}},
  \bibinfo {author} {\bibfnamefont {L.}~\bibnamefont {Wang}}, \bibinfo {author}
  {\bibfnamefont {Q.}~\bibnamefont {Gong}},\ and\ \bibinfo {author}
  {\bibfnamefont {Y.-F.}\ \bibnamefont {Xiao}},\ }\bibfield  {title} {\bibinfo
  {title} {Whispering-gallery microcavities with unidirectional laser
  emission},\ }\href {https://doi.org/10.1002/lpor.201500163} {\bibfield
  {journal} {\bibinfo  {journal} {Laser \& Photonics Reviews}\ }\textbf
  {\bibinfo {volume} {10}},\ \bibinfo {pages} {40} (\bibinfo {year}
  {2016})}\BibitemShut {NoStop}%
\bibitem [{\citenamefont {Xiao}\ \emph {et~al.}(2010)\citenamefont {Xiao},
  \citenamefont {Zou}, \citenamefont {Li}, \citenamefont {Dong}, \citenamefont
  {Han},\ and\ \citenamefont {Gong}}]{xiaoAsymmetricResonantCavities2010}%
  \BibitemOpen
  \bibfield  {author} {\bibinfo {author} {\bibfnamefont {Y.-F.}\ \bibnamefont
  {Xiao}}, \bibinfo {author} {\bibfnamefont {C.-L.}\ \bibnamefont {Zou}},
  \bibinfo {author} {\bibfnamefont {Y.}~\bibnamefont {Li}}, \bibinfo {author}
  {\bibfnamefont {C.-H.}\ \bibnamefont {Dong}}, \bibinfo {author}
  {\bibfnamefont {Z.-F.}\ \bibnamefont {Han}},\ and\ \bibinfo {author}
  {\bibfnamefont {Q.}~\bibnamefont {Gong}},\ }\bibfield  {title} {\bibinfo
  {title} {Asymmetric resonant cavities and their applications in optics and
  photonics: A review},\ }\href {https://doi.org/10.1007/s12200-010-0003-2}
  {\bibfield  {journal} {\bibinfo  {journal} {Frontiers of Optoelectronics in
  China}\ }\textbf {\bibinfo {volume} {3}},\ \bibinfo {pages} {109} (\bibinfo
  {year} {2010})}\BibitemShut {NoStop}%
\bibitem [{\citenamefont {Seemann}\ \emph {et~al.}(2025)\citenamefont
  {Seemann}, \citenamefont {Lukin}, \citenamefont {Häßler}, \citenamefont
  {Gemming},\ and\ \citenamefont {Hentschel}}]{BLG3}%
  \BibitemOpen
  \bibfield  {author} {\bibinfo {author} {\bibfnamefont {L.}~\bibnamefont
  {Seemann}}, \bibinfo {author} {\bibfnamefont {J.}~\bibnamefont {Lukin}},
  \bibinfo {author} {\bibfnamefont {M.}~\bibnamefont {Häßler}}, \bibinfo
  {author} {\bibfnamefont {S.}~\bibnamefont {Gemming}},\ and\ \bibinfo {author}
  {\bibfnamefont {M.}~\bibnamefont {Hentschel}},\ }\bibfield  {title} {\bibinfo
  {title} {Complex dynamics in circular and deformed bilayer graphene-inspired
  billiards with anisotropy and strain},\ }\href
  {https://doi.org/10.3390/sym17020202} {\bibfield  {journal} {\bibinfo
  {journal} {Symmetry}\ }\textbf {\bibinfo {volume} {17}},\ \bibinfo {pages}
  {202} (\bibinfo {year} {2025})}\BibitemShut {NoStop}%
\bibitem [{\citenamefont {Seemann}\ \emph {et~al.}(2024)\citenamefont
  {Seemann}, \citenamefont {Knothe},\ and\ \citenamefont {Hentschel}}]{BLG2}%
  \BibitemOpen
  \bibfield  {author} {\bibinfo {author} {\bibfnamefont {L.}~\bibnamefont
  {Seemann}}, \bibinfo {author} {\bibfnamefont {A.}~\bibnamefont {Knothe}},\
  and\ \bibinfo {author} {\bibfnamefont {M.}~\bibnamefont {Hentschel}},\
  }\bibfield  {title} {\bibinfo {title} {Steering internal and outgoing
  electron dynamics in bilayer graphene cavities by cavity design},\ }\href
  {https://doi.org/10.1088/1367-2630/ad8301} {\bibfield  {journal} {\bibinfo
  {journal} {New Journal of Physics}\ }\textbf {\bibinfo {volume} {26}},\
  \bibinfo {pages} {103045} (\bibinfo {year} {2024})}\BibitemShut {NoStop}%
\bibitem [{\citenamefont {Seemann}\ \emph {et~al.}(2023)\citenamefont
  {Seemann}, \citenamefont {Knothe},\ and\ \citenamefont {Hentschel}}]{BLG1}%
  \BibitemOpen
  \bibfield  {author} {\bibinfo {author} {\bibfnamefont {L.}~\bibnamefont
  {Seemann}}, \bibinfo {author} {\bibfnamefont {A.}~\bibnamefont {Knothe}},\
  and\ \bibinfo {author} {\bibfnamefont {M.}~\bibnamefont {Hentschel}},\
  }\bibfield  {title} {\bibinfo {title} {Gate-tunable regular and chaotic
  electron dynamics in ballistic bilayer graphene cavities},\ }\href
  {https://doi.org/10.1103/PhysRevB.107.205404} {\bibfield  {journal} {\bibinfo
   {journal} {Phys. Rev. B}\ }\textbf {\bibinfo {volume} {107}},\ \bibinfo
  {pages} {205404} (\bibinfo {year} {2023})}\BibitemShut {NoStop}%
\bibitem [{\citenamefont {Schoeppl}\ \emph {et~al.}(2026)\citenamefont
  {Schoeppl}, \citenamefont {Mre{\ifmmode \acute{n}\else
  \'{n}\fi{}}ca-Kolasi{\ifmmode \acute{n}\else \'{n}\fi{}}ska}, \citenamefont
  {Liu}, \citenamefont {Schwarzmaier}, \citenamefont {Richter},\ and\
  \citenamefont {Knothe}}]{BLG4neu}%
  \BibitemOpen
  \bibfield  {author} {\bibinfo {author} {\bibfnamefont {F.}~\bibnamefont
  {Schoeppl}}, \bibinfo {author} {\bibfnamefont {A.}~\bibnamefont {Mre{\ifmmode
  \acute{n}\else \'{n}\fi{}}ca-Kolasi{\ifmmode \acute{n}\else \'{n}\fi{}}ska}},
  \bibinfo {author} {\bibfnamefont {M.-H.}\ \bibnamefont {Liu}}, \bibinfo
  {author} {\bibfnamefont {K.}~\bibnamefont {Schwarzmaier}}, \bibinfo {author}
  {\bibfnamefont {K.}~\bibnamefont {Richter}},\ and\ \bibinfo {author}
  {\bibfnamefont {A.}~\bibnamefont {Knothe}},\ }\bibfield  {title} {\bibinfo
  {title} {Anisotropic transport in gate-defined bilayer graphene cavities},\
  }\href {https://doi.org/10.1103/rv22-w3p8} {\bibfield  {journal} {\bibinfo
  {journal} {Phys. Rev. B}\ }\textbf {\bibinfo {volume} {113}},\ \bibinfo
  {pages} {165402} (\bibinfo {year} {2026})}\BibitemShut {NoStop}%
\bibitem [{\citenamefont {Lin}\ \emph {et~al.}(2026)\citenamefont {Lin},
  \citenamefont {Zhuang}, \citenamefont {Graf}, \citenamefont {Heller},\ and\
  \citenamefont {Keski-Rahkonen}}]{Heller_PNAS-doi:10.1073/pnas.2538081123}%
  \BibitemOpen
  \bibfield  {author} {\bibinfo {author} {\bibfnamefont {J.}~\bibnamefont
  {Lin}}, \bibinfo {author} {\bibfnamefont {Y.}~\bibnamefont {Zhuang}},
  \bibinfo {author} {\bibfnamefont {A.~M.}\ \bibnamefont {Graf}}, \bibinfo
  {author} {\bibfnamefont {E.~J.}\ \bibnamefont {Heller}},\ and\ \bibinfo
  {author} {\bibfnamefont {J.}~\bibnamefont {Keski-Rahkonen}},\ }\bibfield
  {title} {\bibinfo {title} {Shaping chaos in bilayer graphene cavities},\
  }\href {https://doi.org/10.1073/pnas.2538081123} {\bibfield  {journal}
  {\bibinfo  {journal} {Proceedings of the National Academy of Sciences}\
  }\textbf {\bibinfo {volume} {123}},\ \bibinfo {pages} {e2538081123} (\bibinfo
  {year} {2026})}\BibitemShut {NoStop}%
\bibitem [{\citenamefont {Qiu}\ \emph {et~al.}(2022)\citenamefont {Qiu},
  \citenamefont {Zhang}, \citenamefont {Deng}, \citenamefont {Chong},
  \citenamefont {Tai}, \citenamefont {Eckberg},\ and\ \citenamefont
  {Wang}}]{Qiu2022}%
  \BibitemOpen
  \bibfield  {author} {\bibinfo {author} {\bibfnamefont {G.}~\bibnamefont
  {Qiu}}, \bibinfo {author} {\bibfnamefont {P.}~\bibnamefont {Zhang}}, \bibinfo
  {author} {\bibfnamefont {P.}~\bibnamefont {Deng}}, \bibinfo {author}
  {\bibfnamefont {S.~K.}\ \bibnamefont {Chong}}, \bibinfo {author}
  {\bibfnamefont {L.}~\bibnamefont {Tai}}, \bibinfo {author} {\bibfnamefont
  {C.}~\bibnamefont {Eckberg}},\ and\ \bibinfo {author} {\bibfnamefont {K.~L.}\
  \bibnamefont {Wang}},\ }\bibfield  {title} {\bibinfo {title} {Mesoscopic
  transport of quantum anomalous hall effect in the submicron size regime},\
  }\href {https://doi.org/10.1103/PhysRevLett.128.217704} {\bibfield  {journal}
  {\bibinfo  {journal} {Physical Review Letters}\ }\textbf {\bibinfo {volume}
  {128}},\ \bibinfo {pages} {217704} (\bibinfo {year} {2022})}\BibitemShut
  {NoStop}%
\bibitem [{\citenamefont {Pertsova}\ \emph {et~al.}(2016)\citenamefont
  {Pertsova}, \citenamefont {Canali},\ and\ \citenamefont
  {MacDonald}}]{Pertsova2016}%
  \BibitemOpen
  \bibfield  {author} {\bibinfo {author} {\bibfnamefont {A.}~\bibnamefont
  {Pertsova}}, \bibinfo {author} {\bibfnamefont {C.~M.}\ \bibnamefont
  {Canali}},\ and\ \bibinfo {author} {\bibfnamefont {A.~H.}\ \bibnamefont
  {MacDonald}},\ }\bibfield  {title} {\bibinfo {title} {Quantum hall edge
  states in topological insulator nanoribbons},\ }\href
  {https://doi.org/10.1103/PhysRevB.94.121409} {\bibfield  {journal} {\bibinfo
  {journal} {Physical Review B}\ }\textbf {\bibinfo {volume} {94}},\ \bibinfo
  {pages} {121409} (\bibinfo {year} {2016})}\BibitemShut {NoStop}%
\bibitem [{\citenamefont {Martinez}\ \emph {et~al.}(2024)\citenamefont
  {Martinez}, \citenamefont {Qiu}, \citenamefont {Deng}, \citenamefont {Zhang},
  \citenamefont {Ray}, \citenamefont {Tai}, \citenamefont {Wei}, \citenamefont
  {He}, \citenamefont {Wang}, \citenamefont {DuBois},\ and\ \citenamefont
  {Qu}}]{Martinez2024}%
  \BibitemOpen
  \bibfield  {author} {\bibinfo {author} {\bibfnamefont {L.~A.}\ \bibnamefont
  {Martinez}}, \bibinfo {author} {\bibfnamefont {G.}~\bibnamefont {Qiu}},
  \bibinfo {author} {\bibfnamefont {P.}~\bibnamefont {Deng}}, \bibinfo {author}
  {\bibfnamefont {P.}~\bibnamefont {Zhang}}, \bibinfo {author} {\bibfnamefont
  {K.~G.}\ \bibnamefont {Ray}}, \bibinfo {author} {\bibfnamefont
  {L.}~\bibnamefont {Tai}}, \bibinfo {author} {\bibfnamefont {M.-T.}\
  \bibnamefont {Wei}}, \bibinfo {author} {\bibfnamefont {H.}~\bibnamefont
  {He}}, \bibinfo {author} {\bibfnamefont {K.~L.}\ \bibnamefont {Wang}},
  \bibinfo {author} {\bibfnamefont {J.~L.}\ \bibnamefont {DuBois}},\ and\
  \bibinfo {author} {\bibfnamefont {D.-X.}\ \bibnamefont {Qu}},\ }\bibfield
  {title} {\bibinfo {title} {Edge magnetoplasmon dispersion and time-resolved
  plasmon transport in a quantum anomalous hall insulator},\ }\href
  {https://doi.org/10.1103/PhysRevResearch.6.013081} {\bibfield  {journal}
  {\bibinfo  {journal} {Physical Review Research}\ }\textbf {\bibinfo {volume}
  {6}},\ \bibinfo {pages} {013081} (\bibinfo {year} {2024})}\BibitemShut
  {NoStop}%
\bibitem [{\citenamefont {Volkov}\ and\ \citenamefont
  {Mikhailov}(1988)}]{Volkov1988}%
  \BibitemOpen
  \bibfield  {author} {\bibinfo {author} {\bibfnamefont {V.~A.}\ \bibnamefont
  {Volkov}}\ and\ \bibinfo {author} {\bibfnamefont {S.~A.}\ \bibnamefont
  {Mikhailov}},\ }\bibfield  {title} {\bibinfo {title} {Edge magnetoplasmons:
  low-frequency weakly damped excitations in inhomogeneous two-dimensional
  electron systems},\ }\href
  {https://www.jetp.ras.ru/cgi-bin/dn/e_067_08_1639.pdf} {\bibfield  {journal}
  {\bibinfo  {journal} {Soviet Physics JETP}\ }\textbf {\bibinfo {volume}
  {67}},\ \bibinfo {pages} {1639} (\bibinfo {year} {1988})}\BibitemShut
  {NoStop}%
\bibitem [{\citenamefont {Jackson}(1999)}]{Jackson1999}%
  \BibitemOpen
  \bibfield  {author} {\bibinfo {author} {\bibfnamefont {J.~D.}\ \bibnamefont
  {Jackson}},\ }\href@noop {} {\emph {\bibinfo {title} {Classical
  Electrodynamics}}},\ \bibinfo {edition} {3rd}\ ed.\ (\bibinfo  {publisher}
  {John Wiley \& Sons},\ \bibinfo {address} {New York},\ \bibinfo {year}
  {1999})\BibitemShut {NoStop}%
\bibitem [{\citenamefont {Dettmann}\ \emph {et~al.}(2009)\citenamefont
  {Dettmann}, \citenamefont {Morozov}, \citenamefont {Sieber},\ and\
  \citenamefont {Waalkens}}]{Dettmann2009Disk}%
  \BibitemOpen
  \bibfield  {author} {\bibinfo {author} {\bibfnamefont {C.~P.}\ \bibnamefont
  {Dettmann}}, \bibinfo {author} {\bibfnamefont {G.~V.}\ \bibnamefont
  {Morozov}}, \bibinfo {author} {\bibfnamefont {M.}~\bibnamefont {Sieber}},\
  and\ \bibinfo {author} {\bibfnamefont {H.}~\bibnamefont {Waalkens}},\
  }\bibfield  {title} {\bibinfo {title} {Internal and external resonances of
  dielectric disks},\ }\href {https://doi.org/10.1209/0295-5075/87/34003}
  {\bibfield  {journal} {\bibinfo  {journal} {EPL}\ }\textbf {\bibinfo {volume}
  {87}},\ \bibinfo {pages} {34003} (\bibinfo {year} {2009})}\BibitemShut
  {NoStop}%
\bibitem [{\citenamefont {Hentschel}\ \emph {et~al.}(2025)\citenamefont
  {Hentschel}, \citenamefont {Schlötzer},\ and\ \citenamefont
  {Seemann}}]{anisodisk}%
  \BibitemOpen
  \bibfield  {author} {\bibinfo {author} {\bibfnamefont {M.}~\bibnamefont
  {Hentschel}}, \bibinfo {author} {\bibfnamefont {S.}~\bibnamefont
  {Schlötzer}},\ and\ \bibinfo {author} {\bibfnamefont {L.}~\bibnamefont
  {Seemann}},\ }\bibfield  {title} {\bibinfo {title} {Ray–wave correspondence
  in anisotropic mesoscopic billiards},\ }\href
  {https://doi.org/10.3390/e27020132} {\bibfield  {journal} {\bibinfo
  {journal} {Entropy}\ }\textbf {\bibinfo {volume} {27}},\ \bibinfo {pages}
  {132} (\bibinfo {year} {2025})}\BibitemShut {NoStop}%
\bibitem [{\citenamefont {Thouless}\ \emph {et~al.}(1982)\citenamefont
  {Thouless}, \citenamefont {Kohmoto}, \citenamefont {Nightingale},\ and\
  \citenamefont {den Nijs}}]{Thouless1982}%
  \BibitemOpen
  \bibfield  {author} {\bibinfo {author} {\bibfnamefont {D.~J.}\ \bibnamefont
  {Thouless}}, \bibinfo {author} {\bibfnamefont {M.}~\bibnamefont {Kohmoto}},
  \bibinfo {author} {\bibfnamefont {M.~P.}\ \bibnamefont {Nightingale}},\ and\
  \bibinfo {author} {\bibfnamefont {M.}~\bibnamefont {den Nijs}},\ }\bibfield
  {title} {\bibinfo {title} {Quantized hall conductance in a two-dimensional
  periodic potential},\ }\href {https://doi.org/10.1103/PhysRevLett.49.405}
  {\bibfield  {journal} {\bibinfo  {journal} {Physical Review Letters}\
  }\textbf {\bibinfo {volume} {49}},\ \bibinfo {pages} {405} (\bibinfo {year}
  {1982})}\BibitemShut {NoStop}%
\bibitem [{\citenamefont {Haldane}(1988)}]{Haldane1988}%
  \BibitemOpen
  \bibfield  {author} {\bibinfo {author} {\bibfnamefont {F.~D.~M.}\
  \bibnamefont {Haldane}},\ }\bibfield  {title} {\bibinfo {title} {Model for a
  quantum hall effect without landau levels: Condensed-matter realization of
  the ``parity anomaly''},\ }\href
  {https://doi.org/10.1103/PhysRevLett.61.2015} {\bibfield  {journal} {\bibinfo
   {journal} {Physical Review Letters}\ }\textbf {\bibinfo {volume} {61}},\
  \bibinfo {pages} {2015} (\bibinfo {year} {1988})}\BibitemShut {NoStop}%
\bibitem [{\citenamefont {Hegde}\ \emph {et~al.}(2023)\citenamefont {Hegde},
  \citenamefont {Ehmcke},\ and\ \citenamefont {Meng}}]{Hegde2023EdgeSelective}%
  \BibitemOpen
  \bibfield  {author} {\bibinfo {author} {\bibfnamefont {S.~S.}\ \bibnamefont
  {Hegde}}, \bibinfo {author} {\bibfnamefont {T.}~\bibnamefont {Ehmcke}},\ and\
  \bibinfo {author} {\bibfnamefont {T.}~\bibnamefont {Meng}},\ }\bibfield
  {title} {\bibinfo {title} {Edge-selective extremal damping from topological
  heritage of dissipative chern insulators},\ }\href
  {https://doi.org/10.1103/PhysRevLett.131.256601} {\bibfield  {journal}
  {\bibinfo  {journal} {Physical Review Letters}\ }\textbf {\bibinfo {volume}
  {131}},\ \bibinfo {pages} {256601} (\bibinfo {year} {2023})}\BibitemShut
  {NoStop}%
\bibitem [{\citenamefont {Sokolik}\ and\ \citenamefont
  {Lozovik}(2024)}]{Sokolik2024}%
  \BibitemOpen
  \bibfield  {author} {\bibinfo {author} {\bibfnamefont {A.~A.}\ \bibnamefont
  {Sokolik}}\ and\ \bibinfo {author} {\bibfnamefont {Y.~E.}\ \bibnamefont
  {Lozovik}},\ }\bibfield  {title} {\bibinfo {title} {Drift velocity of edge
  magnetoplasmons due to magnetic edge channels},\ }\href
  {https://doi.org/10.1103/PhysRevB.109.165430} {\bibfield  {journal} {\bibinfo
   {journal} {Physical Review B}\ }\textbf {\bibinfo {volume} {109}},\ \bibinfo
  {pages} {165430} (\bibinfo {year} {2024})}\BibitemShut {NoStop}%
\bibitem [{\citenamefont {Boyd}(2001)}]{Boyd2001}%
  \BibitemOpen
  \bibfield  {author} {\bibinfo {author} {\bibfnamefont {J.~P.}\ \bibnamefont
  {Boyd}},\ }\href@noop {} {\emph {\bibinfo {title} {Chebyshev and Fourier
  Spectral Methods}}},\ \bibinfo {edition} {2nd}\ ed.\ (\bibinfo  {publisher}
  {Dover Publications},\ \bibinfo {address} {Mineola, New York},\ \bibinfo
  {year} {2001})\BibitemShut {NoStop}%
\bibitem [{\citenamefont {Bj{\"o}rck}(1996)}]{Bjorck1996}%
  \BibitemOpen
  \bibfield  {author} {\bibinfo {author} {\bibfnamefont {{\AA}.}~\bibnamefont
  {Bj{\"o}rck}},\ }\href {https://doi.org/10.1137/1.9781611971484} {\emph
  {\bibinfo {title} {Numerical Methods for Least Squares Problems}}}\ (\bibinfo
   {publisher} {Society for Industrial and Applied Mathematics},\ \bibinfo
  {address} {Philadelphia},\ \bibinfo {year} {1996})\BibitemShut {NoStop}%
\bibitem [{\citenamefont {Powell}(1964)}]{Powell1964}%
  \BibitemOpen
  \bibfield  {author} {\bibinfo {author} {\bibfnamefont {M.~J.~D.}\
  \bibnamefont {Powell}},\ }\bibfield  {title} {\bibinfo {title} {An efficient
  method for finding the minimum of a function of several variables without
  calculating derivatives},\ }\href {https://doi.org/10.1093/comjnl/7.2.155}
  {\bibfield  {journal} {\bibinfo  {journal} {The Computer Journal}\ }\textbf
  {\bibinfo {volume} {7}},\ \bibinfo {pages} {155} (\bibinfo {year}
  {1964})}\BibitemShut {NoStop}%
\bibitem [{\citenamefont {Vanderbilt}(2018)}]{Vanderbilt2018}%
  \BibitemOpen
  \bibfield  {author} {\bibinfo {author} {\bibfnamefont {D.}~\bibnamefont
  {Vanderbilt}},\ }\href {https://doi.org/10.1017/9781316662205} {\emph
  {\bibinfo {title} {Berry Phases in Electronic Structure Theory: Electric
  Polarization, Orbital Magnetization and Topological Insulators}}}\ (\bibinfo
  {publisher} {Cambridge University Press},\ \bibinfo {year}
  {2018})\BibitemShut {NoStop}%
\bibitem [{\citenamefont {de~Sousa}\ \emph {et~al.}(2025)\citenamefont
  {de~Sousa}, \citenamefont {Gomes},\ and\ \citenamefont
  {Ciftja}}]{deSousa2025}%
  \BibitemOpen
  \bibfield  {author} {\bibinfo {author} {\bibfnamefont {J.~R.}\ \bibnamefont
  {de~Sousa}}, \bibinfo {author} {\bibfnamefont {M.}~\bibnamefont {Gomes}},\
  and\ \bibinfo {author} {\bibfnamefont {O.}~\bibnamefont {Ciftja}},\
  }\bibfield  {title} {\bibinfo {title} {Electrostatic potential of a uniformly
  charged annulus: A study of dimensional crossover},\ }\href
  {https://doi.org/10.1016/j.elstat.2025.104152} {\bibfield  {journal}
  {\bibinfo  {journal} {Journal of Electrostatics}\ }\textbf {\bibinfo {volume}
  {138}},\ \bibinfo {pages} {104152} (\bibinfo {year} {2025})}\BibitemShut
  {NoStop}%
\end{thebibliography}%

\end{document}